\documentclass[10pt,final,doublecolumn]{IEEEtran}
\IEEEoverridecommandlockouts
\usepackage{amsmath}
\usepackage{tikz}
\usepackage{amssymb}

\usepackage{enumitem}
\usepackage{latexsym}
\usepackage{booktabs}
\usepackage{graphicx}
\usepackage{bbding}
\usepackage{indentfirst}
\usepackage{cases}
\usepackage{xcolor}
\usepackage{supertabular}
\usepackage{algorithm,algorithmic}
\usepackage{subeqnarray}
\usepackage{color}
\usepackage{tabularx}
\usepackage{array}
\usepackage{arydshln}
\usepackage{bm}
\usepackage{xcolor}
\usepackage{stfloats}
\usepackage{cancel}
\usepackage{caption}
\DeclareMathOperator{\sig}{sig}
\usetikzlibrary{shapes, arrows, positioning, fit, calc, backgrounds, shadows, shapes.geometric, 3d,decorations.pathreplacing}
\allowdisplaybreaks[4]
\newcolumntype{C}{>{\centering\arraybackslash}X}
\newtheorem{remark}{Remark} 
\begin{document}
\title{Heterogeneous Multi-Agent Reinforcement Learning for SIM-assisted Joint Wave-Digital Beamforming Design}
\author{
    \IEEEauthorblockN{
        Qiyu Chen, 
        Qiao Qi, 
        Jiancheng An, 
        Xinyi Wang, 
        Zhaohui Yang, 
        Xiaoming Chen, and
        Zhaoyang Zhang
    }

    \thanks{
        Qiyu Chen and Qiao Qi are with the 
        School of Information Science and Technology, 
        Hangzhou Normal University, 
        Hangzhou 311121, China. 
        (e-mail: cqqqy12138@163.com; qiqiao@hznu.edu.cn);
    }
    \thanks{
        Jiancheng An is with the 
        School of Electrical and Electronic Engineering, 
        Nanyang Technological University, 
        Singapore 639798. 
        (e-mail: jiancheng\_an@163.com);
    }

    \thanks{
        Xinyi Wang is with the 
        School of Information and Electronics Engineering, 
        Beijing Institute of Technology, 
        Beijing 100081, China. 
        (e-mail: wangxinyi@bit.edu.cn);
    }
    \thanks{
        Zhaohui Yang, Xiaoming Chen, and Zhaoyang Zhang are with the 
        College of Information Science and Electronic Engineering, 
        Zhejiang University, 
        Hangzhou 310027, China. 
        (e-mail: yang\_zhaohui@zju.edu.cn; chen\_xiaoming@zju.edu.cn; zhzy@zju.edu.cn).
    }
}
\maketitle

\begin{abstract}
Stacked intelligent metasurfaces (SIMs) have emerged as a revolutionary technology for 6G, performing advanced wave-based computing to augment the capabilities of conventional digital transceivers directly in the electromagnetic domain. However, optimizing the SIM-assisted joint wave-digital beamforming faces severe challenges due to the high-dimensional coupling between diffractive phase shifts and active digital precoding. To address this, we propose a novel heterogeneous multi-agent proximal policy optimization (H-MAPPO) framework. Unlike conventional black-box approaches, we introduce a hybrid decision-making strategy that respects the system's distinct hardware constraints. Specifically, a digital agent leverages the theoretical structure of optimal active precoding to optimize low-dimensional regularization parameters, whereas multiple distributed wave-domain agents collaboratively explore the complex phase manifold. Furthermore, we design a physics-aware dual-branch neural network that fuses local channel features with global spatial correlations via self-attention mechanisms, enabling effective interference mitigation in the diffractive domain. Extensive simulations demonstrate that the proposed framework achieves superior performance compared to conventional benchmarks while exhibiting robustness against channel uncertainty, validating its potential for sustainable and real-time 6G networks.
\end{abstract}


\section{Introduction}
The paradigm shift toward sixth generation (6G) wireless networks is driven by the stringent requirements for ultra-high spectral efficiency (SE) and ubiquitous connectivity to facilitate data-intensive intelligent applications [1]. To fulfill these demands, the deployment of large-scale antenna arrays has emerged as a cornerstone technology, pushing the boundaries of conventional massive multiple-input multiple-output (mMIMO) systems [2]. However, in dense heterogeneous networks, the achievable capacity of conventional fully digital precoding is bottlenecked by severe inter-user interference and ill-conditioned channel matrices [3]. With the continued scaling of antennas and users, achieving optimal interference management in the digital baseband incurs an exponential growth in computational complexity and establishes a prohibitive latency barrier for delay-sensitive 6G applications [4], [5].

To mitigate these computational bottlenecks, manipulating the propagation environment in the electromagnetic domain has become a critical objective. While hardware implementations utilizing liquid crystal phase shifters [6] or dielectric lenses [7] offer fundamental beam steering capabilities, their deployment in mMIMO systems is often hindered by high insertion losses and integration complexity [8]. Consequently, reconfigurable intelligent surfaces (RIS) have emerged as a scalable alternative [9], [10]. By deploying massive meta-atoms, a RIS enables proactive manipulation of electromagnetic waves with a minimal energy footprint [11]. However, despite these promising features, conventional single-layer RIS is physically constrained by inherent architectural limitations [12]. Specifically, the passive reflection mechanism suffers from the severe double fading effect [13], where the multiplicative path loss drastically reduces the received signal-to-noise ratio (SNR), thereby limiting the capacity for high-order spatial multiplexing [14]. Furthermore, acting as a spatially thin interface, a standard RIS lacks the structural depth to perform sophisticated interference management [15], often resulting in insufficient degrees of freedom (DoFs) to synthesize deep nulls towards victim users [16].

In this context, the stacked intelligent metasurface (SIM) has emerged as a revolutionary wave-based computing architecture [17]. Integrated directly with the antenna array, the SIM features a multi-layer diffractive structure where each layer is populated with a large number of tunable meta-atoms [18]. This volumetric configuration enables the system to function as a diffractive deep neural network (D2NN), performing advanced signal processing at the speed of light [19]. Through intricate interlayer diffractive coupling, the SIM executes complex analog matrix multiplications naturally within the electromagnetic domain [20]. This capability allows the SIM to proactively pre-condition the propagation environment, decorrelating user channels and synthesizing directive beams before the signals are converted to the digital baseband [21]. Consequently, the SIM-assisted joint wave-digital architecture can achieve performance superior to conventional schemes by synergizing the flexibility of active digital precoding with the high-dimensional processing power of passive diffractive layers.

\begin{table*}[t]

\centering
\captionsetup{labelsep=newline, font=sc}
\caption{Comparison With Representative SIM-Assisted Beamforming and Learning Methods}
\label{tab:novelty_comparison}
\resizebox{\textwidth}{!}{%
\begin{tabular}{l*{14}{c}}
\toprule
& \textbf{Our paper} & [18] & [20] & [21] & [24] & [25] & [26] & [27] & [28] & [29] & [30] & [31] & [32] & [33] \\
\midrule

Pure wave-domain beamforming
& & \checkmark & & \checkmark & \checkmark & \checkmark & \checkmark & \checkmark & \checkmark & \checkmark & & \checkmark & \checkmark & \checkmark \\
\hdashline \noalign{\vskip 0.5ex}

Hybrid wave-digital beamforming
& \checkmark & & \checkmark & & & & & & & & \checkmark & & & \\
\hdashline \noalign{\vskip 0.5ex}

Learning-based online optimization
& \checkmark & & & & & & & & & & & \checkmark & \checkmark & \checkmark \\
\hdashline \noalign{\vskip 0.5ex}

MARL-based optimization
& \checkmark & & & & & & & & & & & & & \checkmark \\
\hdashline \noalign{\vskip 0.5ex}

Model-driven action reduction
& \checkmark & & & & & & & & & & & & & \\
\hdashline \noalign{\vskip 0.5ex}

Heterogeneous agent decomposition
& \checkmark & & & & & & & & & & & & & \\
\hdashline \noalign{\vskip 0.5ex}

Physics-aware feature encoding
& \checkmark & & & & & & & & & & & & & \\

\bottomrule
\end{tabular}%
}

\vspace{0.5ex}
\parbox{\textwidth}{\scriptsize
\textit{Note:}
``Hybrid wave-digital beamforming'' refers to the joint use of nontrivial
baseband digital precoding/combining and SIM-based wave-domain processing,
and is distinct from conventional hybrid analog--digital beamforming based
on RF phase-shifter networks.
}
\end{table*}

{\subsection{Related Works}

Existing SIM studies can first be distinguished according to the hardware characteristics of the metasurface and the distribution of spatial-processing functions between the SIM and the baseband processor. A comprehensive overview of SIM-enabled wave-domain signal processing is provided in [17]. From the hardware perspective, most SIM architectures employ passive phase-controllable meta-atoms to manipulate electromagnetic propagation. More general active SIM architectures have also been investigated to compensate for propagation loss and enhance energy or spectral efficiency [22], while related studies have analyzed the performance tradeoffs between active and passive intelligent surfaces [23]. These active/passive classifications mainly characterize the transfer properties of the metasurface and are independent of how beamforming functions are divided between the SIM and the digital baseband.

From the signal-processing perspective, a major branch of SIM research focuses on pure wave-domain beamforming, where the multi-layer metasurface performs the primary spatial transformation through cascaded electromagnetic propagation and conventional high-dimensional digital precoding is largely avoided. Early studies demonstrated multi-user beamforming and holographic MIMO processing directly in the wave domain [18], [24]. More recent works further investigated electromagnetic-domain interference-free precoding [25], integrated sensing and communications [26], physical-layer security [27], and integrated communication and computation [28]. The broader transceiver architecture and signal-processing capabilities of SIM-assisted MIMO systems are further discussed in [29]. These studies demonstrate that multi-layer diffractive propagation can perform sophisticated spatial processing directly in the electromagnetic wave domain.

A comparatively smaller body of work retains nontrivial digital-domain processing together with SIM-based wave-domain processing. In [20], a SIM-based transceiver is developed for near-field wideband systems, where multi-layer metasurfaces and digital-domain processing jointly contribute to the transceiver design. Related holographic MIMO studies have also considered joint optimization of SIM configurations and active-domain transmission variables [21]. SIM-assisted cell-free architectures involving both metasurface configuration and digital-domain processing have been investigated in [30]. These studies are closely related to the hybrid wave-digital beamforming architecture considered in this work, where SIM-based wave-domain processing and digital baseband processing perform complementary functions. This concept is distinct from conventional hybrid analog--digital beamforming [4], [5], where the analog stage is typically implemented using RF phase-shifter networks rather than cascaded electromagnetic propagation inside a multi-layer SIM.

From the algorithmic perspective, conventional SIM-assisted beamforming designs predominantly rely on iterative numerical optimization for each channel realization. To reduce the resulting online computational burden, learning-based optimization has recently attracted increasing attention. Liu \emph{et al.} [31] developed a DRL-based framework for sum-rate optimization in SIM-assisted multi-user MISO systems. Hu \emph{et al.} [32] further employed TD3 for statistical-CSI-based SIM optimization, while Zhu \emph{et al.} [33] introduced MARL for joint power allocation and SIM phase-shift design in cell-free mMIMO systems. These studies demonstrate the potential of data-driven policies for SIM configuration, but generally employ conventional or generic action representations for the underlying control variables.

Related learning-based studies for RIS-assisted systems provide additional algorithmic insights. Zhu \emph{et al.} [34] employed MARL for joint precoding and phase-shift optimization in RIS-assisted cell-free mMIMO systems. Model-driven learning has also been investigated to incorporate analytical beamforming knowledge into neural-network optimization. In particular, Jin \emph{et al.} [35] developed a model-driven deep-learning framework for low-complexity joint beamforming, while [36] further integrated model-driven structures with deep reinforcement learning. Although these RIS-based methods provide valuable algorithmic references for MARL and structure-aware beamforming optimization, their physical architectures differ from the multi-layer diffractive SIM considered in this work.

As summarized in Table~I, existing SIM-assisted studies have investigated pure wave-domain beamforming, hybrid wave-digital processing, learning-based optimization, and multi-agent control from different perspectives. However, existing learning-based approaches generally do not jointly exploit the functional heterogeneity between the wave and digital domains, the analytical structure of digital beamforming, and physics-aware channel representations. Motivated by this gap, we develop a structure-aware H-MAPPO framework for the established hybrid wave-digital beamforming problem. The proposed framework integrates heterogeneous agent decomposition, model-driven digital action design, and physics-aware feature extraction, rather than treating the joint beamforming variables as a unified black-box action.}

\subsection{Contributions}
In this paper, we develop a structure-aware H-MAPPO framework for SIM-assisted joint wave-digital beamforming. Rather than introducing a new physical beamforming architecture, the proposed framework incorporates the functional heterogeneity and analytical structure of the established joint beamforming problem into multi-agent policy learning. The main contributions are summarized as follows:

\begin{enumerate}

\item {
We develop a heterogeneous multi-agent learning framework tailored to the complementary functions of the wave and digital domains. The layer-wise SIM agents perform wavefront shaping and effective-channel preconditioning, while a separate digital-domain agent handles active precoding control and residual multi-user interference management. This functional decomposition avoids treating physically distinct beamforming variables as a unified black-box action.
}

\item {
We introduce a model-driven digital actor that learns a compact set of power-allocation and regularization parameters and reconstructs the digital precoder through an analytical beamforming structure. Compared with directly learning the full complex precoding matrix, this structured parameterization substantially reduces the digital-domain action space and enforces the aggregate transmit-power constraint through the action mapping.
}

\item {
We design a physics-aware policy network that separately extracts effective-channel features and inter-user correlation information, with multi-head self-attention further capturing long-range channel dependencies. Comparative and component-level ablation results demonstrate the effectiveness of the heterogeneous policy decomposition, model-driven digital parameterization, and physics-aware feature representation.
}

\end{enumerate}

\subsection{Organization and Notations}
The rest of this paper is organized as follows.
Section II introduces a SIM-assisted communication system model, then formulates the joint optimization problem and further makes an equivalent transformation to reduce the optimization complexity.
Section III elaborates on the proposed novel H-MAPPO framework, including the Markov decision process (MDP) formulation, the dual-branch network design, the adopted training algorithm, and complexity analysis.
Section IV presents numerical simulation results to validate the effectiveness and robustness of the proposed scheme compared to benchmarks.
Finally, Section V concludes the paper.

\emph{Notations}: In this paper, scalars are denoted by italic letters, while boldface lowercase and uppercase letters represent column vectors and matrices, respectively.
Calligraphic fonts, such as $\mathcal{K}$, are utilized to indicate sets, while the set difference is denoted by $\setminus$.
The superscripts $(\cdot)^T$, $(\cdot)^H$, and $(\cdot)^{-1}$ stand for the transpose, Hermitian transpose, and matrix inversion, respectively.
The Euclidean ($l_2$) norm of a vector and the Frobenius norm of a matrix are symbolized by $\|\cdot\|$ and $\|\cdot\|_F$, respectively.
The operators $|\cdot|$ and $\text{Re}\{\cdot\}$ return the modulus and the real component of a complex number.
$\mathbb{E}\{\cdot\}$, $\nabla$, and $\text{diag}(\cdot)$ correspond to the statistical expectation, the gradient operator, and the diagonalization operation, respectively.
The notation $\mathcal{CN}(\boldsymbol{\mu}, \mathbf{C})$ implies a circularly symmetric complex Gaussian distribution with mean $\boldsymbol{\mu}$ and covariance $\mathbf{C}$.
$\mathbf{I}_N$ denotes the $N \times N$ identity matrix.
Finally, $\mathbb{C}^{m \times n}$ and $\mathbb{R}^{m \times n}$ denote the vector spaces of $m \times n$ complex and real matrices.

\section{System Model}
\begin{figure}[!t]
 \centering
 \captionsetup{labelsep=period} 
 \includegraphics[width=1\columnwidth]{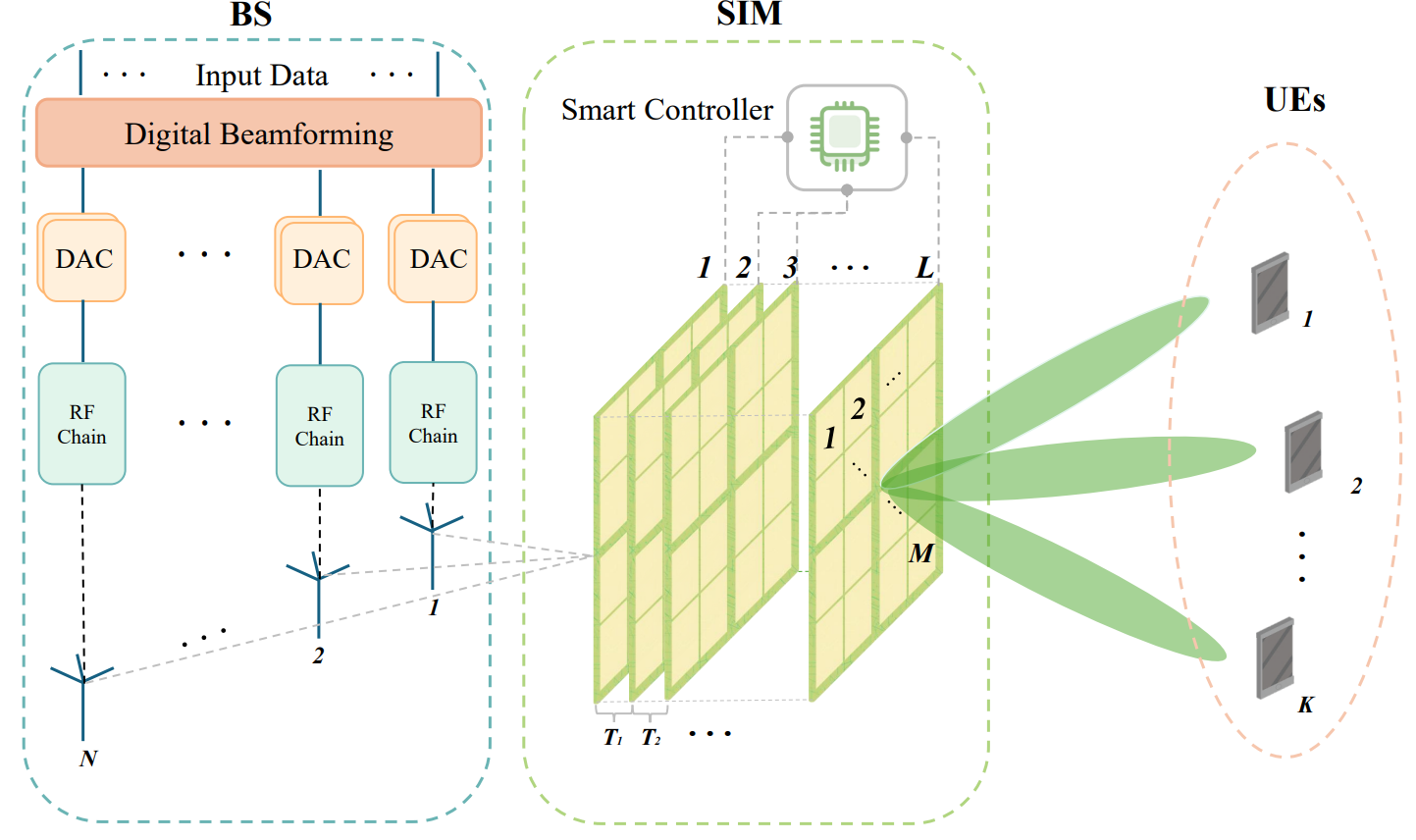}
 \captionsetup{justification=justified}
 \caption{A SIM-assisted downlink communication system.}
\end{figure}
Let us consider a SIM-assisted downlink communication system, as depicted in Fig. 1.
The system comprises a base station (BS) equipped with a uniform planar array (UPA) of $N$ antennas and a set of $K$ single-antenna user equipment (UE).
Let $\mathcal{N} \triangleq \{1, \dots, N\}$ and $\mathcal{K} \triangleq \{1, \dots, K\}$ denote the index sets of the BS antennas and the UEs, respectively. Integrated directly in front of the BS antenna array, the SIM features a multi-layer diffractive architecture capable of performing advanced wave-domain processing.
Specifically, the SIM consists of $L$ vertically stacked metasurface layers, where each layer contains $M$ passive meta-atoms.
Let $\mathcal{L} \triangleq \{1, \dots, L\}$ and $\mathcal{M} \triangleq \{1, \dots, M\}$ represent the sets of layers and meta-atoms per layer, respectively.
Through a dedicated smart controller connected to the BS, the electromagnetic response of each meta-atom can be dynamically adjusted.
This arrangement allows the SIM to impose adjustable phase shifts on the electromagnetic waves passing through it, thereby collaboratively reshaping the signal propagation in the wave domain.

Building upon this programmable wave-shaping capability, we adopt a joint wave-digital beamforming architecture that integrates the digital processing at the BS with the analog wave manipulation at the SIM. 
Note that the proposed architecture does not eliminate digital precoding. Instead, the wave- and digital-domain components perform complementary functions. The multi-layer SIM reshapes the transmitted wavefront and preconditions the effective user channels, thereby improving their spatial separability before active interference suppression. The digital precoder subsequently performs stream formation, power allocation, and residual multi-user interference management. Therefore, the SIM should be interpreted as partially offloading spatial processing to the wave domain rather than completely replacing conventional digital beamforming.
First, in the digital domain, the BS utilizes a digital precoder to mitigate inter-user interference and allocate power among UEs.
Subsequently, in the wave domain, the transmit signals traverse through the SIM layers, where the cascaded phase modulations effectively function as an analog beamformer to further orthogonalize the user channels and enhance the signal strength at the desired receivers.
Advancing beyond traditional fully digital beamforming that relies solely on baseband processing to manage interference [4], this hybrid wave-digital architecture introduces an additional layer of electromagnetic computing. By synergizing the active digital precoding with passive wave-domain diffraction, it effectively enhances the system's interference mitigation capability, thereby achieving superior performance and robustness in complex environments.
In the following subsections, we will elaborate on the physical channel modeling, then formulate the joint optimization problem and make an equivalent problem
transformation.

\begin{remark}
In practical large-scale antenna systems, the hardware constraint $N < M$ is typically adopted to reduce the number of RF chains. While a conventional fully digital precoder necessitates a $K \times M$ matrix multiplication to exploit the spatial DoFs provided by $M$ elements, the proposed SIM-based architecture employs a lower-dimensional $K \times N$ digital precoder. By performing wave-domain beamforming through $M$ meta-atoms per layer, the SIM effectively maps the $N$-dimensional signals into a higher-dimensional electromagnetic space. This design allows the system to approximate the interference mitigation and beamforming gain of a $K \times M$ fully digital baseline while significantly reducing the hardware overhead.
\end{remark}

\subsection{Channel Model}

The downlink signal transmission from the BS to the $k$-th UE undergoes three cascaded propagation stages, traversing from the BS antenna array to the first layer of the SIM, diffracting layer-by-layer through the metasurfaces, and finally propagating from the last layer of the SIM to the UEs.

First, we initiate the channel modeling by characterizing the diffractive wave propagation. Consider the BS antenna array as layer $0$, while the SIM consists of layers $1$ to $L$. For any target layer $l \in \mathcal{L}$, let $\mathbf{T}_{l-1}$ denote the transmission coefficient matrix from the preceding $(l-1)$-th layer to the $l$-th layer. Based on the Rayleigh-Sommerfeld diffraction theory [37], the channel gain $[\mathbf{T}_{l-1}]_{m,m'}$ describing the transmission from the $m'$-th element on the $(l-1)$-th layer to the $m$-th element on the $l$-th layer is derived as
\begin{equation}
    [\mathbf{T}_{l-1}]_{m,m'} = \frac{A_t \cos \chi_{l}^{m,m'}}{d_{l}^{m,m'}} \left( \frac{1}{2\pi d_{l}^{m,m'}} - j\frac{1}{\lambda} \right) e^{j\frac{2\pi d_{l}^{m,m'}}{\lambda}},
\end{equation}
where $A_t$ is the area of each meta-atom, $\lambda$ is the carrier wavelength, $d_{l}^{m,m'}$ is the transmission distance, and $\chi_{l}^{m,m'}$ denotes the angle between the propagation direction and the normal of the metasurface. More precisely, for the inter-layer propagation, i.e., $l \in \mathcal{L} \setminus \{1\}$, the matrix dimension is $\mathbf{T}_{l-1} \in \mathbb{C}^{M \times M}$, while for the initial feed link from the BS to the SIM, i.e., $l=1$, the matrix is denoted as $\mathbf{T}_0 \in \mathbb{C}^{M \times N}$ and is obtained using (1) by substituting the geometric parameters of the BS antennas [24]. Managed by a smart controller, each meta-atom in the SIM offers an independently tunable phase shift. To facilitate the overall system design, the complete set of $L \times M$ phase shifts is aggregated into a single vector $\boldsymbol{\theta} = [\theta_{1,1}, \dots, \theta_{L,M}]^T \in \mathbb{R}^{LM \times 1}$, where $\theta_{l,m} \in [0, 2\pi)$ denotes the phase shift of the $m$-th meta-atom on the $l$-th layer. In this context, the diagonal phase control matrix for the $l$-th layer of SIM is represented by $\boldsymbol{\Theta}_l = \text{diag}(e^{j\theta_{l,1}}, \dots, e^{j\theta_{l,M}}) \in \mathbb{C}^{M \times M}$. Consequently, the aggregate wave-domain beamforming matrix at the BS enhanced by SIM can be expressed in the cascaded form as
\begin{equation}
    \mathbf{W}(\boldsymbol{\theta}) = \boldsymbol{\Theta}_L \mathbf{T}_{L-1} \boldsymbol{\Theta}_{L-1} \cdots \mathbf{T}_1 \boldsymbol{\Theta}_1 \mathbf{T}_0 \in \mathbb{C}^{M \times N}.
\end{equation}

Following this, we consider the channel from the last layer of the SIM to the $k$-th UE, denoted by $\mathbf{h}_{k}^{\text{SIM}} \in \mathbb{C}^{M \times 1}$. Given the rich scattering environment typically found in user vicinities [11], $\mathbf{h}_{k}^{\text{SIM}}$ is assumed to follow a spatially correlated Rayleigh fading distribution [38], i.e., $\mathbf{h}_{k}^{\text{SIM}} \sim \mathcal{CN}(\mathbf{0}, \beta_k \mathbf{R}_{\text{SIM}})$, where $\beta_k$ represents the path loss and the positive semidefinite matrix $\mathbf{R}_{\text{SIM}}$ captures the spatial correlation among the meta-atoms on the last layer. Under the assumption of isotropic scattering with uniformly distributed multipath components, the elements of this spatial correlation matrix can be expressed as $[\mathbf{R}_{\text{SIM}}]_{m,m'} = \text{sinc}(2r_{m,m'}/\lambda)$ [38], where $r_{m,m'}$ denotes the spatial separation between the $m$-th and $m'$-th meta-atoms.

Finally, by synthesizing the three cascaded propagation paths derived above, the equivalent end-to-end channel vector from the BS to the $k$-th UE is formulated as
\begin{equation}
    \mathbf{h}_k(\boldsymbol{\theta}) = \mathbf{W}(\boldsymbol{\theta})^H \mathbf{h}_{k}^{\text{SIM}} \in \mathbb{C}^{N \times 1}.
\end{equation}
This equivalent channel vector encapsulates the composite propagation environment, integrating both the fixed diffraction effects and the programmable phase shifts introduced by the SIM layers.
Crucially, this formulation underpins the joint beamforming design by explicitly characterizing how the tunable SIM parameters $\boldsymbol{\theta}$ manipulate the effective channel between the BS and the UE.

\begin{remark}
The spatially correlated Rayleigh model adopted above represents a rich-scattering baseline scenario for the last-SIM-layer-to-UE link. 
At mmWave frequencies, sparse propagation with a limited number of dominant paths can also arise, particularly in geometrically structured environments. 
Therefore, in addition to the correlated Rayleigh model, we further evaluate the proposed H-MAPPO framework under the Saleh--Valenzuela sparse geometric channel model in Section IV. 
The results demonstrate that the proposed framework remains effective under both rich-scattering and sparse mmWave channel conditions.
\end{remark}

\subsection{Signal Transmission}

As illustrated in the system model, we consider a hybrid precoding architecture that seamlessly integrates digital baseband processing with wave-domain signal shaping.
The transmission process initiates in the digital domain, where the BS maps the input data streams to the RF hardware.
Let $s_k$ denote the independent data symbol intended for the $k$-th UE, which follows a standard complex normal distribution with zero mean and unit variance.
To facilitate multi-user spatial multiplexing, the BS employs a digital precoder to distribute the $K$ data streams across the $N$ RF chains.
Specifically, the digital beamforming vector $\mathbf{v}_k \in \mathbb{C}^{N \times 1}$ applies complex weights to the symbol $s_k$, effectively controlling the amplitude and phase of the signal for each chain.
Subsequently, the precoded baseband signals are processed by $N$ parallel digital-to-analog converters (DACs) and up-converted to the carrier frequency through the corresponding RF chains.
Therefore, the aggregate transmitted signal vector $ \mathbf{x} \in \mathbb{C}^{N \times 1} $, driving the $N$ transmit antennas before propagating through the SIM can be mathematically formulated as the linear superposition of the precoded data streams for all UEs as follows
\begin{equation}
\mathbf{x} = \sum\limits_{k=1}^{K} \mathbf{v}_k s_k.
\end{equation}
Based on the equivalent end-to-end channel derived in (3), the received signal $y_k \in \mathbb{C}$ at the $k$-th UE can be expressed as
\begin{align}
    y_k &= \mathbf{h}_k^H(\boldsymbol{\theta}) \mathbf{x} + n_k \notag \\
        &= \underbrace{\mathbf{h}_k^H(\boldsymbol{\theta}) \mathbf{v}_k s_k}_{\text{Desired Signal}} + \underbrace{\sum_{j \in \mathcal{K} \setminus \{k\}} \mathbf{h}_k^H(\boldsymbol{\theta}) \mathbf{v}_j s_j}_{\text{Inter-user Interference}} + \underbrace{n_k}_{\text{Noise}},
\end{align}
where $n_k \sim \mathcal{CN}(0, \sigma_k^2)$ represents the additive white Gaussian noise (AWGN) at the $k$-th UE with variance $\sigma_k^2$. Then, letting the aggregate digital precoding matrix be $\mathbf{V} = [\mathbf{v}_1, \dots, \mathbf{v}_K] \in \mathbb{C}^{N \times K}$, the signal-to-interference-plus-noise ratio (SINR) for the $k$-th UE is given by
\begin{equation}
    \gamma_k(\mathbf{V}, \boldsymbol{\theta}) = \frac{|\mathbf{h}_k^H(\boldsymbol{\theta}) \mathbf{v}_k|^2}{\sum\limits_{j \in \mathcal{K} \setminus \{k\}} |\mathbf{h}_k^H(\boldsymbol{\theta}) \mathbf{v}_j|^2 + \sigma_k^2}.
\end{equation}
Accordingly, the achievable rate of the $k$-th UE is given by
\begin{equation}
    R_k(\mathbf{V}, \boldsymbol{\theta}) = \log_2\left( 1 + \gamma_k(\mathbf{V}, \boldsymbol{\theta}) \right).
\end{equation}
\subsection{Problem Formulation and Transformation}

To enhance the system performance, our primary objective is to maximize the WSR by jointly optimizing the active digital precoder $\mathbf{V}$ and the passive wave-domain phase shifts $\boldsymbol{\theta}$. In particular, this joint optimization problem can be mathematically formulated as
\begin{subequations} 
\begin{align}
    \max_{\mathbf{V}, \boldsymbol{\theta}} \quad & \sum_{k=1}^{K} \alpha_k R_k(\mathbf{V}, \boldsymbol{\theta}) \\
    \text{s.t.} \quad & \sum_{k=1}^{K} \|\mathbf{v}_k\|^2 \le P_{\max}, \\
    & \theta_{l,m} \in [0, 2\pi), \quad \forall l \in \mathcal{L}, m \in \mathcal{M},
\end{align}
\end{subequations}
where $\alpha_k$ denotes the priority weight for the $k$-th UE, and $P_{\max}$ represents the maximum transmit power budget at the BS.

Since the optimization of $\boldsymbol{\theta}$ is strictly constrained by the unit-modulus property, and the digital precoder $\mathbf{V}$ introduces a high-dimensional continuous search space under the aggregate power constraint, direct optimization is computationally inefficient and prone to sub-optimal convergence. To this end, we leverage the specific mathematical structure of the optimal solution to simplify the problem formulation. Based on the first-order optimality conditions of the WSR maximization problem, the optimal digital beamforming vector $\mathbf{v}_k^*$ for UE $k$ is known to align with the direction of the regularized channel inversion [39]. Consequently, the precoder can be decomposed into a normalized spatial direction and a scalar power allocation component, which can be expressed as
\begin{equation} 
    \mathbf{v}_k = \sqrt{p_k} \frac{\tilde{\mathbf{v}}_k(\boldsymbol{\lambda}, \boldsymbol{\theta})}{\|\tilde{\mathbf{v}}_k(\boldsymbol{\lambda}, \boldsymbol{\theta})\|},
\end{equation}
where $p_k \ge 0$ represents the transmit power allocated to UE $k$. Here, the unnormalized beamforming direction $\tilde{\mathbf{v}}_k$ is fully parameterized by the effective channel and a regularization vector as follows
\begin{equation} \label{eq:bf_direction}
    \tilde{\mathbf{v}}_k(\boldsymbol{\lambda}, \boldsymbol{\theta}) = \left( \mathbf{I}_N + \sum_{j=1}^{K} \frac{\lambda_j}{\sigma^2} \mathbf{h}_j(\boldsymbol{\theta}) \mathbf{h}_j^H(\boldsymbol{\theta}) \right)^{-1} \mathbf{h}_k(\boldsymbol{\theta}),
\end{equation}
where $\lambda_j \ge 0$ acts as a generalized Lagrange multiplier reflecting the interference cost. By substituting the structure (9) and (10) into the problem (8), the original high-dimensional optimization of $\mathbf{V}$ is transformed into the joint design of the power allocation vector $\mathbf{p} = [p_1, \dots, p_K]^T$ and the regularization parameters $\boldsymbol{\lambda}=[\lambda_1, \dots, \lambda_K]^T$. 

Instead of directly exploring the $N \times K$ complex entries of the digital precoder $\mathbf{V}$, this analytical transformation strictly compresses the action space dimension of the digital domain agent to $2K$. The resulting dimensionality is completely independent of the number of BS antennas $N$, which effectively decouples the algorithmic learning complexity from the physical array scale. Such a fundamental structural reduction not only accelerates the convergence of the heterogeneous multiagent network but also renders the overall joint wave-digital beamforming framework highly scalable and particularly suitable for real time mMIMO deployments.

Finally, the original optimization problem (8) is reformulated with respect to the optimization variable set $\{\mathbf{p}, \boldsymbol{\lambda}, \boldsymbol{\theta}\}$ as
\begin{subequations}
\begin{align}
    \max_{\mathbf{p}, \boldsymbol{\lambda}, \boldsymbol{\theta}} \quad & \sum_{k=1}^{K} \alpha_k R_k(\mathbf{p}, \boldsymbol{\lambda}, \boldsymbol{\theta}) \\
    \text{s.t.} \quad & \sum_{k=1}^{K} p_k \le P_{\max}, \label{eq:power_constraint}\\
    & p_k \ge 0, \quad \forall k \in \mathcal{K}, \\
    & \lambda_k \ge 0, \quad \forall k \in \mathcal{K}, \\
    & \theta_{l,m} \in [0, 2\pi), \quad \forall l \in \mathcal{L}, m \in \mathcal{M}.
\end{align}
\end{subequations}

While the reformulation in (11) significantly contracts the search space, the resulting problem remains challenging owing to the intricate non-convex coupling among $\boldsymbol{\theta}$, $\boldsymbol{\lambda}$, and $\mathbf{p}$. Conventional iterative approaches like BCD suffer from high computational latency due to inefficient parameter exploration that fails to leverage structural knowledge for accelerated convergence, making them unsuitable for real-time applications. To circumvent these limitations, we use a DRL method to address this challenging optimization problem and propose a novel H-MAPPO framework tailored to the system's heterogeneity.

\section{Proposed H-MAPPO Framework}
In this section, we present the details of the model-driven H-MAPPO framework to solve the reformulated joint optimization problem in (11). 
As illustrated in Fig. 2, the proposed framework establishes a collaborative multi-agent architecture that explicitly aligns the algorithmic decision-making process with the joint wave-digital beamforming structure of the SIM-assisted communication system. 
In this architecture, the global system state comprising the effective channel and interference topology is first mapped into high-dimensional latent features via a shared physics-aware encoder. 
Subsequently, the control policy is decoupled into two parallel domains, where multiple distributed wave-domain agents and a model-driven digital-domain agent collaboratively generate the phase configuration and beamforming hyperparameters to form a joint action.
To address the challenge of dimensionality and the distinct physical characteristics of the optimization variables, we define the $L+1$ heterogeneous agents as follows:

\begin{itemize}
    \item $L$ Cooperative Wave-Domain Agents: We assign distinct agents to the SIM layers, where the $l$-th agent exclusively controls the phase configuration $\boldsymbol{\theta}_l$ of the $l$-th layer. They cooperatively explore the phase manifold to effectively reshape the diffractive channel environment.
    \item One Model-Driven Digital-Domain Agent: Instead of generating the full precoding matrix $\mathbf{V}$, this agent learns to output the low-dimensional structural hyperparameters $\{\mathbf{p}, \boldsymbol{\lambda}\}$. These parameters are then deterministically mapped to the physical beamformers via the closed-form expressions in (9) and (10). Such a design significantly reduces the action dimension from $\mathcal{O}(NK)$ to $\mathcal{O}(K)$, ensuring faster convergence and strict satisfaction of power constraints.
\end{itemize}

 This heterogeneous design not only strictly enforces the hardware constraints but also significantly accelerates learning convergence by confining the search space within the theoretically optimal beamforming structure. In the following subsections, we elaborate on the MDP formulation, the specific network architecture, and training algorithm.

\begin{figure}[!t]
 \centering
 \captionsetup{labelsep=period} 
 \includegraphics[width=1\columnwidth]{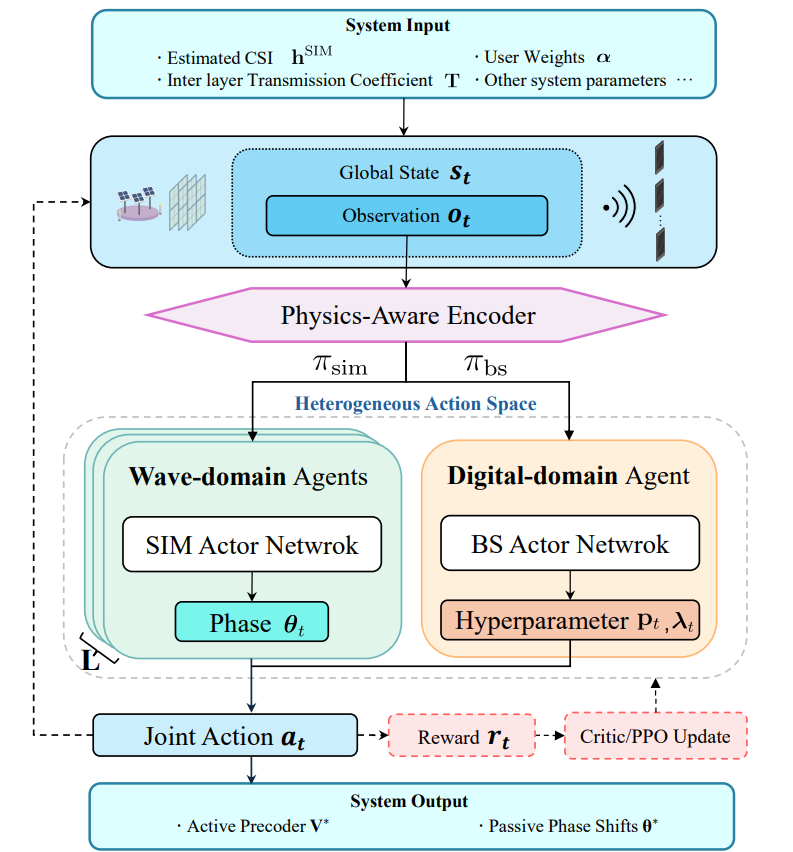}
 \captionsetup{justification=justified}
 \caption{The proposed H-MAPPO Framework.}
\end{figure}

\subsection{Multi-Agent MDP Formulation}
Given the distributed nature of the SIM hardware architecture and the intrinsic partial observability of the channel environment, we formulate the joint wave-digital beamforming design as a decentralized partially observable Markov decision process (Dec-POMDP). The key elements are defined as follows:

\begin{enumerate}[label=\arabic*)]
    \item \textit{State and Observation Space:} 
    Let $\mathbf{H}_{\text{eff}}(\boldsymbol{\theta}) \triangleq [\mathbf{h}_1(\boldsymbol{\theta}), \dots, \mathbf{h}_K(\boldsymbol{\theta})] \in \mathbb{C}^{N \times K}$ denote the aggregate effective channel matrix.
    To capture the diffractive propagation environment, the global state $s_t$ is defined by the effective channel resulting from the previous phase configuration and the corresponding user spatial correlation matrix as follows
    \begin{equation}
    s_t = \{ \mathbf{H}_{\text{eff}}^{(t-1)}, \mathbf{R}_{\text{user}}^{(t-1)} \},
    \end{equation}
    where $\mathbf{R}_{\text{user}}^{(t-1)} = (\mathbf{H}_{\text{eff}}^{(t-1)})^H \mathbf{H}_{\text{eff}}^{(t-1)}$. The off-diagonal entries of $\mathbf{R}_{\text{user}}$ explicitly quantify the inter-user interference levels inherent in the current beamspace.
    Each agent $i$ receives a local observation $o_{t,i}$ comprising normalized environmental features derived from $s_t$ and its own operational status.

\item \textit{Heterogeneous Action Space:} 
The action design is tailored to the distinct hardware constraints of the hybrid architecture, forming a heterogeneous joint action space. In this context, the global joint action vector $\mathbf{a}_t$ consists of the aggregated phase configuration of the SIM and the active digital precoding matrix
\begin{equation}
    \mathbf{a}_t = \{ \boldsymbol{\theta}_t, \mathbf{V}_t \}.
\end{equation}
To strictly satisfy hardware constraints and facilitate stable learning, the agents generate these physical actions via specific parameterizations:
\begin{itemize}
    \item Wave-Domain Actions: Circumventing the phase discontinuity problem inherent in cyclic phase constraints, the $l$-th wave-domain agent outputs continuous Cartesian coordinates for its $M$ meta-atoms, i.e., $\tilde{\mathbf{a}}_{t,l}^{\text{SIM}} = [x_{t,1}^{(l)}, y_{t,1}^{(l)}, \dots, x_{t,M}^{(l)}, y_{t,M}^{(l)}]^T \in \mathbb{R}^{2M}$. The physical phase shift $\boldsymbol{\theta}_t$ is then recovered via a differentiable geometric projection where $\theta_{t,m}^{(l)} = \operatorname{atan2}(y_{t,m}^{(l)}, x_{t,m}^{(l)})$.
    \item Digital-Domain Action: The digital agent employs the model-driven strategy. Instead of generating the full precoding matrix directly, it outputs the structural hyperparameters $\tilde{\mathbf{a}}_{t}^{\text{BS}} = [\mathbf{p}_t^T, \boldsymbol{\lambda}_t^T]^T \in \mathbb{R}_{+}^{2K}$, where $\mathbf{p}_t$ and $\boldsymbol{\lambda}_t$ denote the power allocation weights and interference regularization parameters, respectively. These parameters are then used to reconstruct the active precoder $\mathbf{V}_t$ via the closed-form structure derived in (9)-(10).
\end{itemize}
    \item \textit{Physics-Aware Reward Function:} 
    To guide the agents toward WSR maximization while proactively mitigating interference, we design a composite reward function $r_t$ based on the updated phase configuration $\boldsymbol{\theta}_t$ as follows
    \begin{equation}
        r_t = \sum_{k=1}^K \alpha_k R_k^{(t)} - \eta \underbrace{\sum_{i=1}^{K} \sum_{j \neq i} \frac{|\mathbf{h}_i(\boldsymbol{\theta}_t)^H \mathbf{h}_j(\boldsymbol{\theta}_t)|^2}{\|\mathbf{h}_i(\boldsymbol{\theta}_t)\|^2 \|\mathbf{h}_j(\boldsymbol{\theta}_t)\|^2}}_{\text{Correlation Penalty}}.
    \end{equation}
    where $\eta \ge 0$ denotes the predefined decorrelation weight that balances the trade-off between the primary sum rate maximization objective and the spatial interference penalty. Here, the second term acts as a physics-aware regularization penalty. By minimizing the normalized off-diagonal energy of $\mathbf{R}_{\text{user}}^{(t)}$, it incentivizes the wave-domain agents to orthogonalize user channels directly, thereby reducing the interference suppression burden on the digital precoder.
\end{enumerate}

The ultimate objective of this Dec-POMDP formulation is to find a cooperative joint policy $\boldsymbol{\pi} = \{\pi_{\text{sim}}^{(1)}, \dots, \pi_{\text{sim}}^{(L)}, \pi_{\text{bs}}\}$ that maximizes the expected discounted cumulative reward.
To address the continuous and heterogeneous nature of the defined action spaces, we adopt the centralized training with decentralized execution (CTDE) paradigm [33]. 
Under this framework, the parameterized stochastic policies $\pi_{\boldsymbol{\psi}_i}$ are defined as multivariate Gaussian distributions for both agent types. 
Consequently, assuming conditional independence among agents during the decentralized execution, the joint policy $\boldsymbol{\pi}$ can be factorized as the product of these local policies, i.e., $\boldsymbol{\pi}(\mathbf{a}_t | s_t) = \prod_{i} \pi_{\boldsymbol{\psi}_i}(\mathbf{a}_{t,i} | o_{t,i})$. 
Under this factorized policy, the centralized critic estimates the team-level value $V_{\phi}(s_t)$ from the global state, providing a baseline for the shared advantage estimate. Each actor updates its policy using its own probability ratio and the shared advantage, while relying only on local observations during execution. However, this shared advantage does not isolate agent-specific contributions or perform explicit counterfactual credit assignment.

\begin{remark}
During offline training, the global state $s_t$ is directly generated by the simulation environment based on the theoretical diffraction model. 
During online inference, the state transition is performed virtually within the BS processor using the estimated CSI, e.g., $\mathbf{h}_k^{\mathrm{SIM}}$, which can be acquired via existing SIM channel estimation methods [22]. 
The BS then computes $\mathbf{h}_k(\boldsymbol{\theta})$ via (3) to recursively update the virtual state, thereby avoiding repeated over-the-air pilot transmission and feedback. 
The robustness against CSI errors and model mismatches is evaluated in Fig.~8.
\end{remark}

\subsection{Dual-Branch Network Architecture}

\begin{figure*}[!t]  
 \centering
 \captionsetup{labelsep=period} 
\includegraphics [width=1\textwidth] {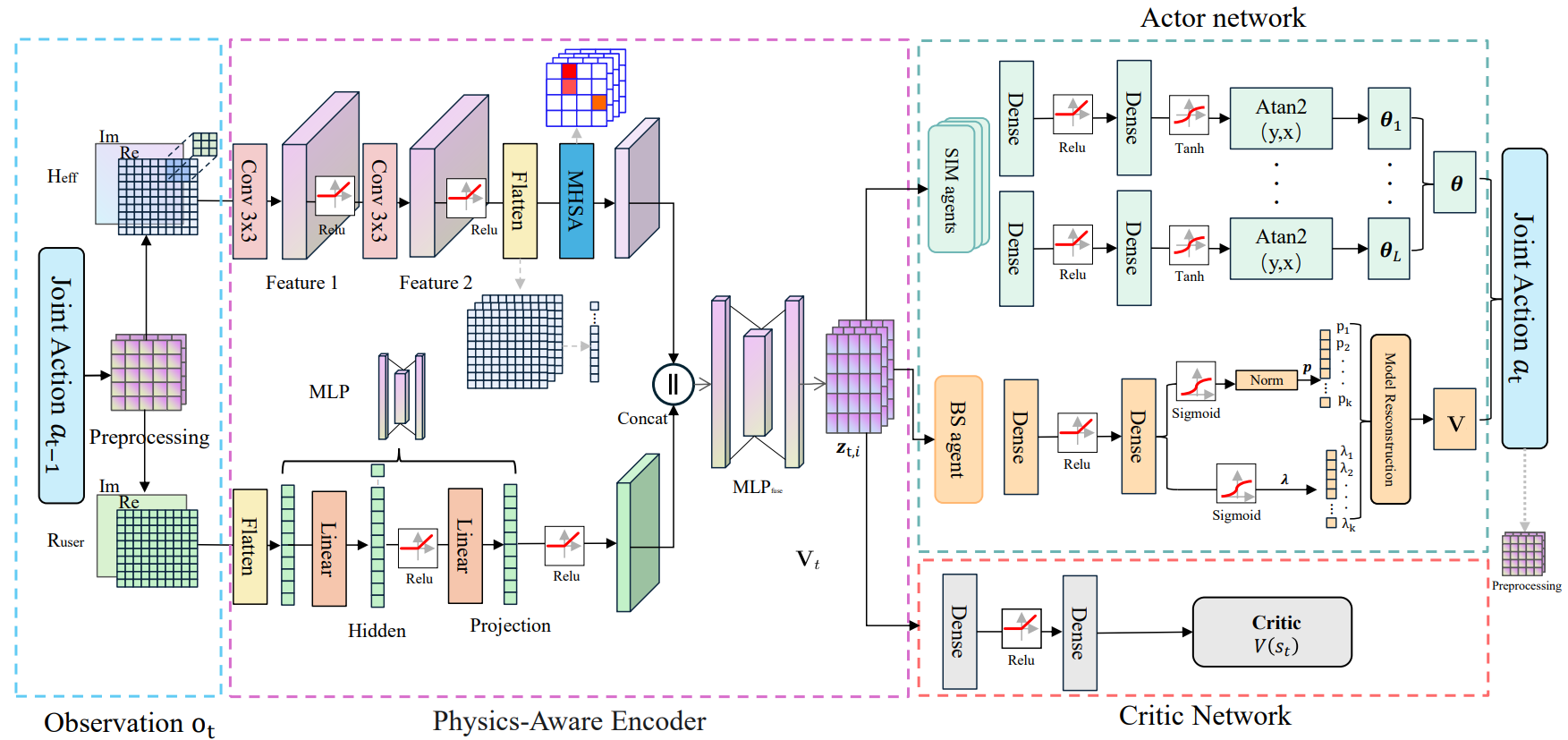} 
\caption{Architecture of the proposed physics-aware dual-branch neural network.}
\label{model}
\end{figure*}

To implement the stochastic policies governed by the H-MAPPO framework, we design a physics-aware dual-branch neural network architecture. As illustrated in Fig. 3, this architecture is specifically tailored to process the multi-modal CSI and generate the heterogeneous joint actions defined in Section III-A. Specifically, the architecture is composed of a shared physics-aware encoder for feature extraction, heterogeneous actor networks for wave-digital control, and a centralized critic network for global value estimation.

\subsubsection{Physics-Aware Feature Encoder}
The shared encoder $f_{\omega}(\cdot)$ extracts a compact latent representation from the local observation $o_{t,i}$. 
Recognizing that the effective channel matrix and the user spatial correlation matrix exhibit distinct geometric properties, we employ parallel processing pathways as follows
\begin{itemize}
    \item Channel Feature Branch: To bridge the gap between complex-valued channel data and real-valued neural networks, the real and imaginary parts of the effective channel $\mathbf{H}_{\text{eff}}$ are stacked to serve as distinct input channels. As depicted in Fig. 3, they are subsequently processed by a hierarchical convolutional neural network (CNN) to capture local spatial features [40]. Following the convolutional layers, an MHSA module is applied to extract global dependencies and long-range interactions within the channel sequence [41].
    
    \item Interference Topology Branch: Simultaneously, the interference topology branch processes the user spatial correlation matrix $\mathbf{R}_{\text{user}}$, which is derived from the effective channel $\mathbf{H}_{\text{eff}}$ to characterize mutual interference levels. Specifically, the real and imaginary components of $\mathbf{R}_{\text{user}}$ are flattened and projected via a multi-layer perceptron (MLP) to model the global interference topology inherent in the current beamspace [42].
\end{itemize}
The features extracted from both branches, along with the previous joint action history, are concatenated to form a unified latent embedding $\mathbf{z}_{t,i}$.

\subsubsection{Heterogeneous Actor Networks}
Based on the shared embedding $\mathbf{z}_{t,i}$, two domain-specific actor networks are employed to generate the distinct components of the joint action vector $\mathbf{a}_t$.

\begin{itemize}
    \item Wave-Domain Actor: This module maps the latent embedding to the parameters of a Gaussian distribution, sampling continuous Cartesian coordinates $\mathbf{a}_{t,l}^{\text{SIM}} \in \mathbb{R}^{2M}$ that are subsequently projected onto the phase manifold. Notably, stochastic exploration of the massive SIM phase shifters at the onset of training can cause severe effective channel fluctuations, preventing the digital agent from learning a stable baseline policy. 
    To mitigate this cold-start challenge, we introduce a transparent initialization strategy for the final linear layer weights $\mathbf{W}_{\text{out}}$ and bias $\mathbf{b}_{\text{out}}$:
    \begin{equation}
        \mathbf{W}_{\text{out}} \sim \mathcal{U}(-\epsilon, \epsilon), \quad \mathbf{b}_{\text{out}}^{(x)} \leftarrow 1.0, \quad \mathbf{b}_{\text{out}}^{(y)} \leftarrow 0,
    \end{equation}
    where $\mathcal{U}(-\epsilon, \epsilon)$ denotes a uniform distribution with $\epsilon \ll 1$.
    This configuration yields near-zero phase shifts, making the SIM layers initially behave as transparent windows so that the digital agent can establish a valid power allocation policy before the wave-domain agents gradually reshape the propagation environment.

    \item Digital-Domain Actor: This module generates the structural hyperparameters $\mathbf{a}_{t}^{\text{BS}}$ for the model-driven reconstruction. It outputs the unnormalized power logits $\tilde{\mathbf{p}}_t$ and the regularization parameters $\boldsymbol{\lambda}_t$. To strictly enforce the aggregate power constraint in (11b), the raw logits are processed by a specialized normalization layer
    \begin{equation}
       p_{t,k} = \sig(\tilde{p}_{t,k}) \bigg/ \sum_{j=1}^K \sig(\tilde{p}_{t,j}) \cdot P_{\max}
    \end{equation}
    where $\sig(\cdot)$ denotes the sigmoid function. This operation naturally projects the unbounded neural network outputs onto the feasible power simplex while maintaining differentiability for backpropagation. The resulting $\{\mathbf{p}_t, \boldsymbol{\lambda}_t\}$ are then fed into the reconstruction module to synthesize the active precoder $\mathbf{V}_t$.
\end{itemize}

\subsubsection{Centralized Critic Network}
Adhering to the CTDE paradigm, the centralized critic network $V_{\boldsymbol{\phi}}(s_t)$ aims to estimate the long-term performance of the joint policy. 
Specifically, to reduce computational overhead, the centralized critic shares the physics-aware encoder $f_{\omega}(\cdot)$ with the actor networks to obtain a $256$-dimensional fused representation of the global state $s_t$. The resulting feature vector is processed by a dedicated $256$-$64$-$1$ MLP value head, where the hidden layer employs $64$ neurons with a rectified linear unit (ReLU) activation function and the output layer produces the scalar state-value estimate $V_{\phi}(s_t)$.
During training, the critic is updated to minimize the discrepancy between the predicted value and the actual accumulated return. 
Leveraging the reward function defined in (14), this objective is formulated as minimizing the squared temporal difference (TD) error in the following
\begin{equation}
    L(\boldsymbol{\phi}) = \mathbb{E} \left[ \left( r_t + \delta V_{\boldsymbol{\phi}}(s_{t+1}) - V_{\boldsymbol{\phi}}(s_t) \right)^2 \right],
\end{equation}
where $\delta$ is the discount factor.
By minimizing the TD error in (17), the critic learns a team-level value estimate that serves as a baseline for the shared advantage used in actor updates. This design is intended to support cooperative policy learning, although its effect on advantage variance is not separately quantified.

\subsection{H-MAPPO Training Algorithm}
We now introduce our H-MAPPO training algorithm. During the training phase, the heterogeneous agents interact with the stochastic environment for a fixed horizon to collect experience trajectories. At each step $t$, the shared physics-aware encoder $f_{\omega}(\cdot)$ processes the observation $o_t$ to synthesize the latent embedding $\mathbf{z}_{t,i}$. Driven by this shared context, the wave-domain agents and the digital-domain agent independently sample their actions, jointly reshaping the channel environment to yield a reward $r_t$. Finally, the collected tuples are stored in a replay buffer $\mathcal{D}$.

To update the network parameters, we maximize the composite objective function, which integrates the PPO clipped surrogate objective, the value function error, and an entropy bonus
\begin{equation}
    J(\boldsymbol{\psi}, \boldsymbol{\phi}) = \mathbb{E}_t [ L_t^{\text{CLIP}}(\boldsymbol{\psi}) - c_1 L_t^{\text{VF}}(\boldsymbol{\phi}) + c_2 S[\pi_{\boldsymbol{\psi}}] ],
\end{equation}
where $\boldsymbol{\psi}$ and $\boldsymbol{\phi}$ denote the trainable parameters of the heterogeneous actor networks and the centralized critic network, respectively. 
Here, $S[\pi_{\boldsymbol{\psi}}]$ represents the entropy of the stochastic policy, which serves as a regularizer to encourage exploration and prevent premature convergence.
The coefficients $c_1$ and $c_2$ weight the value estimation error and the entropy bonus, while the detailed definitions of the clipped loss $L_t^{\text{CLIP}}$ and value loss $L_t^{\text{VF}}$ follow the standard PPO implementation [33]. 
The training and inference procedures are summarized in Algorithm~1, where $T_{\mathrm{step}}$ and $T_{\mathrm{inf}}$ denote the number of steps per offline training episode and the number of virtual updates per online inference cycle, respectively.
\begin{remark}
It is worth noting that, leveraging the internal state recursion described in Remark 1, our proposed H-MAPPO framework adopts a train-offline and infer-virtually protocol. During the online inference phase, the agents perform iterative optimization within the BS's digital processor based on the estimated CSI, rather than interacting with the physical environment. This strategy effectively eliminates the signaling overhead and feedback latency, making it practical for real-time 6G systems.
\end{remark}

\begin{algorithm}[t]
\caption{H-MAPPO Training and Inference}
\label{alg:mappo}
\begin{algorithmic}[1]
\STATE \textbf{Init:} Networks $\boldsymbol{\psi}, \boldsymbol{\phi}, \omega$ and Replay Buffer $\mathcal{D}$.
\STATE \textbf{Offline Training:}
\FOR{episode $= 1$ to $E_{\text{total}}$}
    \STATE Reset env; Observe $s_1$.
    \FOR{$t = 1$ to $T_{\text{step}}$}
        \STATE Get latent features $\mathbf{z}_{t,i} \leftarrow f_{\omega}(o_t)$.
        \STATE Sample $\mathbf{a}_{t}^{\text{SIM}} \sim \pi_{\text{sim}}$ and $\mathbf{a}_{t}^{\text{BS}} \sim \pi_{\text{bs}}$.
        \STATE Execute $\mathbf{a}_t$; Get $r_t, s_{t+1}$; Store transition in $\mathcal{D}$.
    \ENDFOR
    \STATE Compute advantages via GAE.
    \STATE Update $\boldsymbol{\psi}, \boldsymbol{\phi}, \omega$ to maximize (18).
    \STATE Clear $\mathcal{D}$.
\ENDFOR
\STATE \textbf{Online Inference:}
\STATE \textbf{Input:} Estimated CSI $\hat{\mathbf{h}}_{k}^{\text{SIM}}$. Init virtual $s_0$.
\FOR{$t = 1$ to $T_{\text{inf}}$}
    \STATE Get deterministic actions $\mathbf{a}_{t}^{\text{SIM}}, \mathbf{a}_{t}^{\text{BS}}$ from policies.
    \STATE Update virtual state $s_{t}$ via (3) and (12).
\ENDFOR
\STATE \textbf{Output:} Apply $\boldsymbol{\theta}_{T_{\text{inf}}}$ and $\mathbf{V}_{T_{\text{inf}}}$ to hardware.
\end{algorithmic}
\end{algorithm}
\subsection{Complexity Analysis}

The computational overhead of the proposed H-MAPPO framework within the virtual inference loop is dominated by three primary operations: global feature extraction via MHSA, model-driven beamforming reconstruction, and virtual state updating. First, within the physics-aware encoder, the computational bottleneck lies in the MHSA module. 
Processing a flattened channel sequence of length $NK$, the self-attention mechanism incurs a quadratic complexity of $\mathcal{O}((NK)^2 d_{\text{model}})$, where $d_{\text{model}}$ denotes the hidden feature dimension [41].
Second, the model-driven reconstruction requires computing the regularized channel inversion to satisfy the structural constraints, entailing a cubic complexity of $\mathcal{O}(N^3)$.
Third, executing the virtual state transition requires updating the effective channel $\mathbf{h}_k(\boldsymbol{\theta})$ at each step based on the new phase configuration. 
Given $L$ SIM layers with $M$ meta-atoms, calculating the cascaded channel propagation involves matrix multiplications that scale as $\mathcal{O}(K L M^2)$.
Consequently, aggregating these dominant terms over the virtual optimization horizon $T_{\text{inf}}$, the total computational complexity per coherence block is approximately
\begin{equation}
    \mathcal{C}_{\text{total}} \approx \mathcal{O}\left( T_{\text{inf}} \left( (NK)^2 d_{\text{model}} + N^3 + KLM^2 \right) \right).
\end{equation}

\begin{remark}
Unlike conventional feedback-based iterative schemes, the proposed framework performs the $T_{\text{inf}}$ virtual updates entirely within the BS processor through internal state recursion, without requiring repeated over-the-air pilot transmission and feedback. Therefore, its online latency is primarily determined by local computation rather than iterative communication signaling. As empirically evaluated in Section IV, a complete $T_{\text{inf}}=50$ virtual inference cycle requires an average of $3.88$\,ms on the considered hardware.
\end{remark}

\section{Simulation Results}

\begin{table}[htbp]
    \centering
    \captionsetup{labelsep=newline} 
    \captionsetup{labelsep=newline, font=sc}
    \caption{Simulation Parameters}
    \label{tab:system_and_hyperparameters}
    \resizebox{1\columnwidth}{!}{%
    \begin{tabular}{lc|lc}
        \toprule
        \textbf{Parameter} & \textbf{Value} & \textbf{Parameter} & \textbf{Value} \\
        \midrule
        BS antennas ($N$) & 32 & Users ($K$) & 10 \\
        SIM layers ($L$) & 4 & Meta-atoms per layer ($M$) & 64 \\
        Max. transmit power ($P_{\max}$) & 30 dBm & Noise power ($\sigma^2$) & $-174$ dBm/Hz \\
        Decorrelation weight ($\eta$) & 6.0 & Hidden dimension ($d_{\text{hidden}}$) & 256 \\
        Attention heads ($N_{\text{head}}$) & 4 & Training episodes ($E_{\text{total}}$) & 15,000 \\
        Steps per episode ($T_{\text{step}}$) & 100 & Learning rate ($\mu_{\text{lr}}$) & 0.00003 \\
        Discount factor ($\gamma$) & 0.99 & GAE parameter ($\lambda_{\text{GAE}}$) & 0.95 \\
        PPO clip ratio ($\epsilon$) & 0.1 & PPO update epochs ($K_{\text{epoch}}$) & 3 \\
        Mini-batch size ($B_{\text{batch}}$) & 256 & Entropy coefficient ($c_{\text{ent}}$) & 0.0001 \\
        Value loss coefficient ($c_{\text{val}}$) & 0.5 & Inference steps ($T_{\text{inf}}$) & 50 \\
        \bottomrule
    \end{tabular}%
    }
\end{table}

This section evaluates the efficacy and robustness of the proposed H-MAPPO scheme through extensive simulations. The default system settings are listed in Table II and are used throughout the analysis unless noted otherwise. We consider a downlink scenario where the BS equipped with $N$ antennas is located at the center of a circular cell with radius $100$ m, serving $K$ single-antenna users uniformly distributed within the cell.
The large-scale fading is characterized by the path loss model $PL_{\text{dB}} = 32.4 + 21 \log_{10}(D) + 20 \log_{10}(f_c)$ [43], where $D$ denotes the 3D transmission distance in meters, and the carrier frequency is set to $f_c=28$ GHz. Regarding the SIM hardware construction, the metasurface layers are stacked with a total thickness of $T_{\text{SIM}}=5\lambda$, resulting in a uniform interlayer spacing of $d_{\text{Layer}}=T_{\text{SIM}}/L$, where $L$ and $\lambda$ denote the number of layers and the carrier wavelength, respectively. Furthermore, each meta-atom is modeled as a square element with dimensions $d_x=d_y=\lambda/2$, corresponding to an effective aperture area of $A_t=d_xd_y=\lambda^2/4$ [18]. Finally, each data point in the following figures is the result of numerous independent channel trials to minimize random fluctuations.  Specifically, Figs.~4--6 illustrate offline training performance across learning episodes, whereas Figs.~7--11 report post-training inference performance using fixed policies and $T_{\mathrm{inf}}=50$ deterministic virtual updates on independent test channels.

\textit{Computational implementation:} The proposed H-MAPPO model contains approximately $1.28\times10^6$ trainable parameters. All experiments were implemented in PyTorch on a workstation equipped with an Intel Core i5-14600K CPU and an NVIDIA GeForce RTX 5060 GPU. The average training time is $1.66$\,s per episode, corresponding to approximately $4.61$\,h to reach convergence at around $10^4$ episodes. The offline training episodes use $T_{\text{step}}=100$ steps, whereas the online virtual inference loop uses the independent horizon $T_{\text{inf}}=50$. Moreover, the average end-to-end latency of the $T_{\text{inf}}$ virtual inference loop is $3.88$\,ms. The associated computational complexity is analyzed in Section III-D.

%

\begin{table}[ht]
\centering
\caption{Online Execution Latency Comparison}
\label{tab:latency}
\setlength{\tabcolsep}{5pt}
\begin{tabular}{@{}llr@{}}
\hline
Scheme & Online Procedure & Latency (ms) \\
\hline
Traditional AO & WMMSE + PGM & 124.60 \\
Monolithic SAC & 1 policy evaluation & 5.35 \\
Monolithic PPO & 1 policy evaluation & 5.12 \\
MADDPG & 1 joint actor evaluation & 4.85 \\
\textbf{Proposed H-MAPPO} & \textbf{50 virtual updates} & \textbf{3.88} \\
\hline
\end{tabular}
\end{table}

Table~III compares the mean latency of the complete online optimization procedure under the configuration $(N,K,L,M)=(32,10,4,64)$. Traditional alternating optimization (AO) scheme runs on an Intel Core i5-14600K CPU, while the DRL methods use an NVIDIA GeForce RTX 5060 GPU for neural-network inference. Thus, the comparison reflects the online performance of the respective implementations rather than a hardware-matched evaluation of computational efficiency. Each result averages $1{,}000$ independent channel trials after $100$ untimed warm-up runs, measured using a high-resolution wall-clock timer with PyTorch CUDA synchronization enforced before and after each GPU measurement to account for asynchronous execution. AO scheme terminates when $|R^{(t)}-R^{(t-1)}|/R^{(t-1)}\leq 10^{-4}$ or after $100$ outer iterations. The timing covers the complete online procedure from the available estimated CSI to the final SIM phases and digital precoder, including applicable feature processing, policy evaluations, virtual state updates, action mapping, and precoder reconstruction, while excluding offline training and over-the-air CSI acquisition.

\begin{figure}[!t]
 \centering
 \captionsetup{labelsep=period} 
 \includegraphics[width=1\columnwidth]{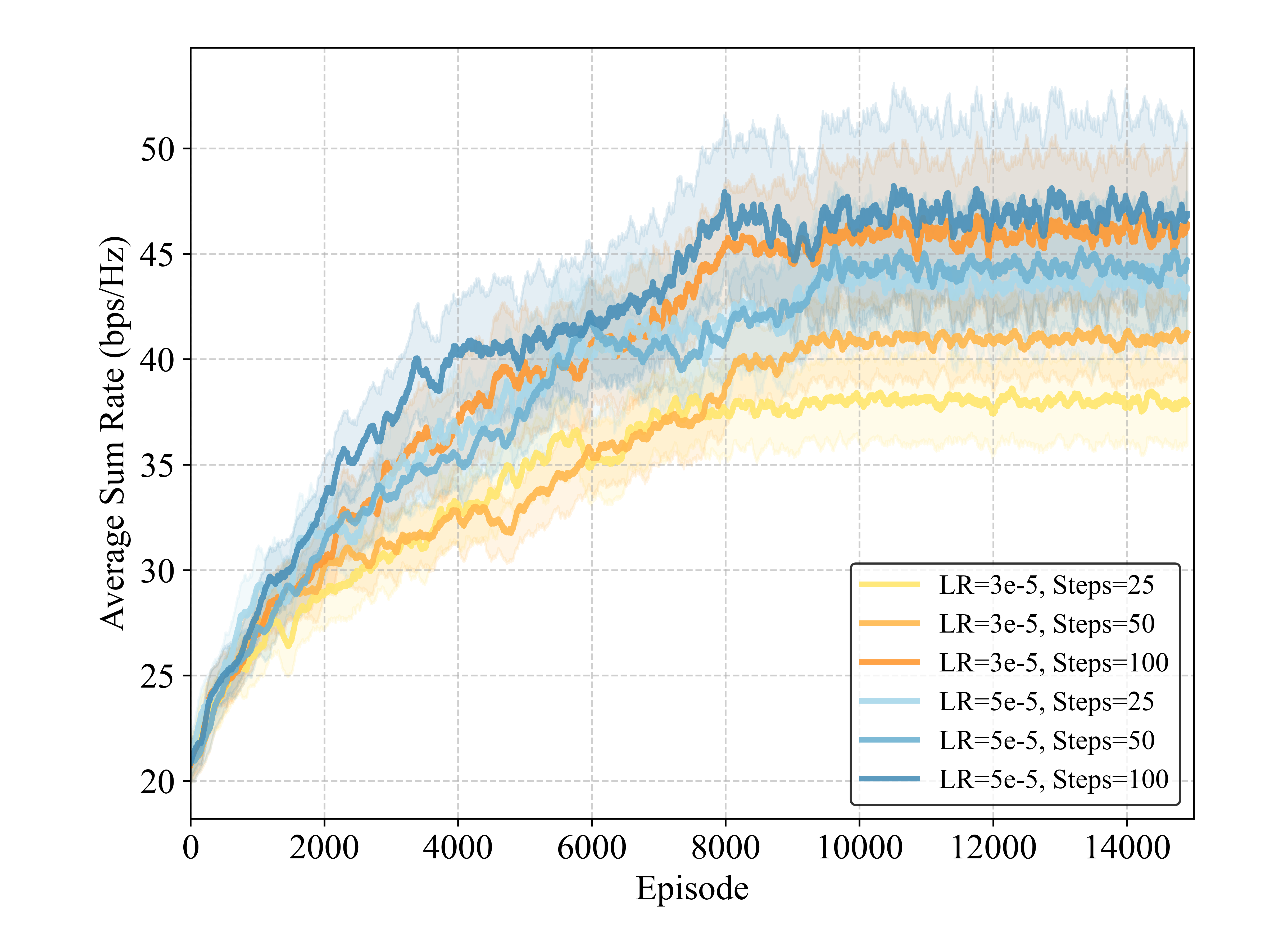}
 \captionsetup{justification=justified}
 \caption{Convergence behavior of the proposed H-MAPPO algorithm in terms of average sum rate versus training episodes.}
\end{figure}

Fig.~4 compares different learning rates and training horizons, while the subsequent training experiments adopt the default $T_{\mathrm{step}}=100$.
The average sum rate exhibits a rapid ascent during the initial training phase.
This immediate improvement is primarily attributed to the employed transparent initialization strategy, which mitigates cold-start fluctuations by enabling the digital-domain agent to promptly establish a power allocation baseline before the wave-domain agents actively intervene.
Subsequently, the steady growth is driven by the distributed wave-domain agents, which leverage the global interference topology features extracted by the dual-branch architecture to fine-tune the phase shifts for diffractive interference mitigation.
The eventual stabilization of the performance curve confirms that the heterogeneous agents have successfully synchronized their distinct decision-making scales to reach a robust cooperative equilibrium.
\begin{figure}[!t]
 \centering
 \captionsetup{labelsep=period} 
 \includegraphics[width=1\columnwidth]{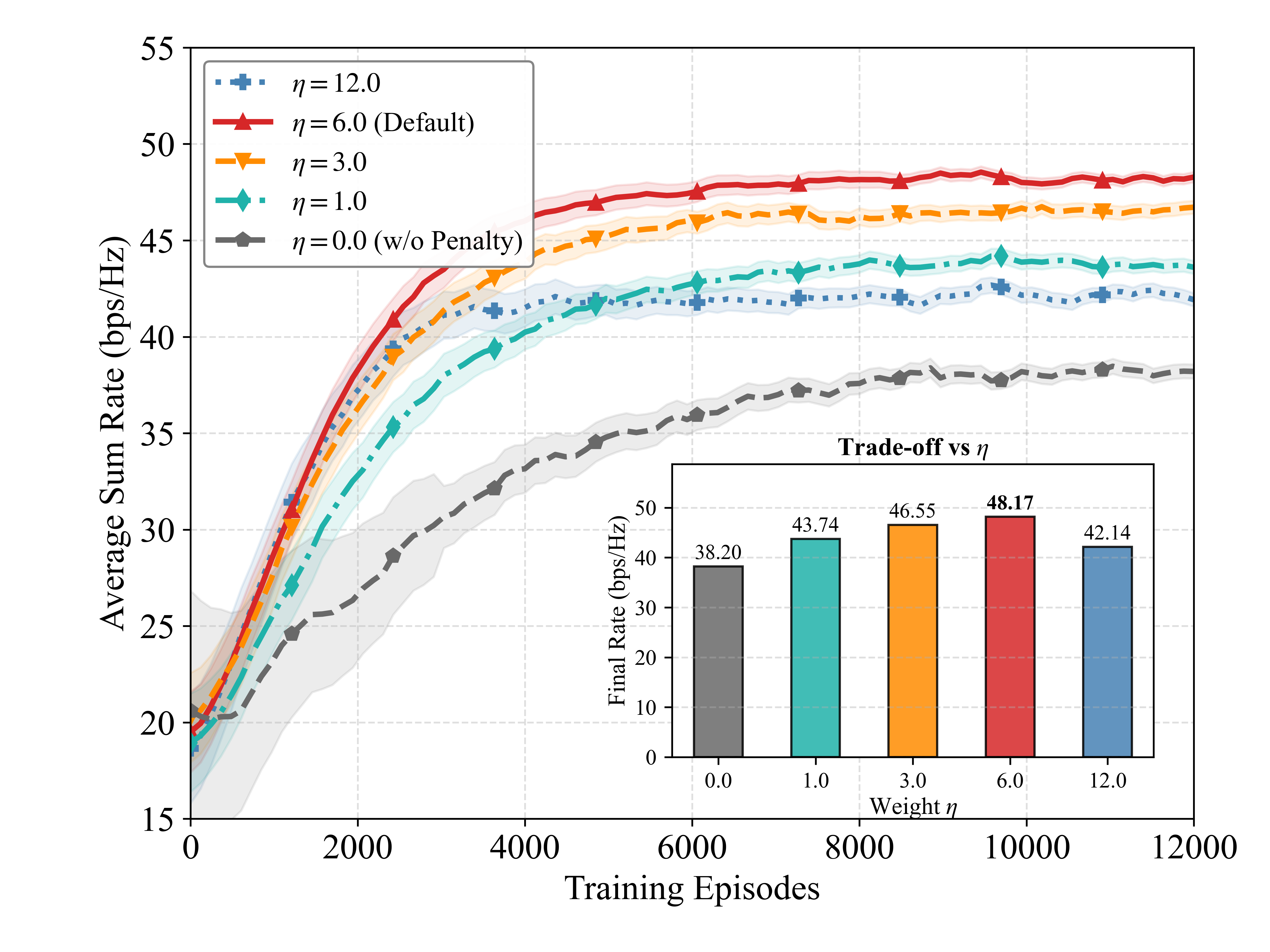}
 \captionsetup{justification=justified}
 \caption{Sensitivity analysis of the decorrelation weight $\eta$ on convergence stability and final sum-rate performance.}
\end{figure}

To evaluate the channel-correlation penalty in (14), Fig.~5 presents a sensitivity analysis over different $\eta$. 
When $\eta=0$, the lack of explicit spatial guidance leads to slower convergence and a lower final sum rate of $38.20$ bps/Hz. 
Increasing $\eta$ improves convergence and performance, with the highest final sum rate of $48.17$ bps/Hz achieved at $\eta=6.0$, as summarized in the inset of Fig.~5.
However, an excessive weight of $\eta=12.0$ reduces the sum rate to $42.14$ bps/Hz by overemphasizing channel decorrelation at the expense of useful signal gain. 
Therefore, under the considered configuration, $\eta=6.0$ provides the best trade-off between convergence stability and sum-rate performance.

\begin{figure}[!t]
 \centering
 \captionsetup{labelsep=period} 
 \includegraphics[width=1\columnwidth]{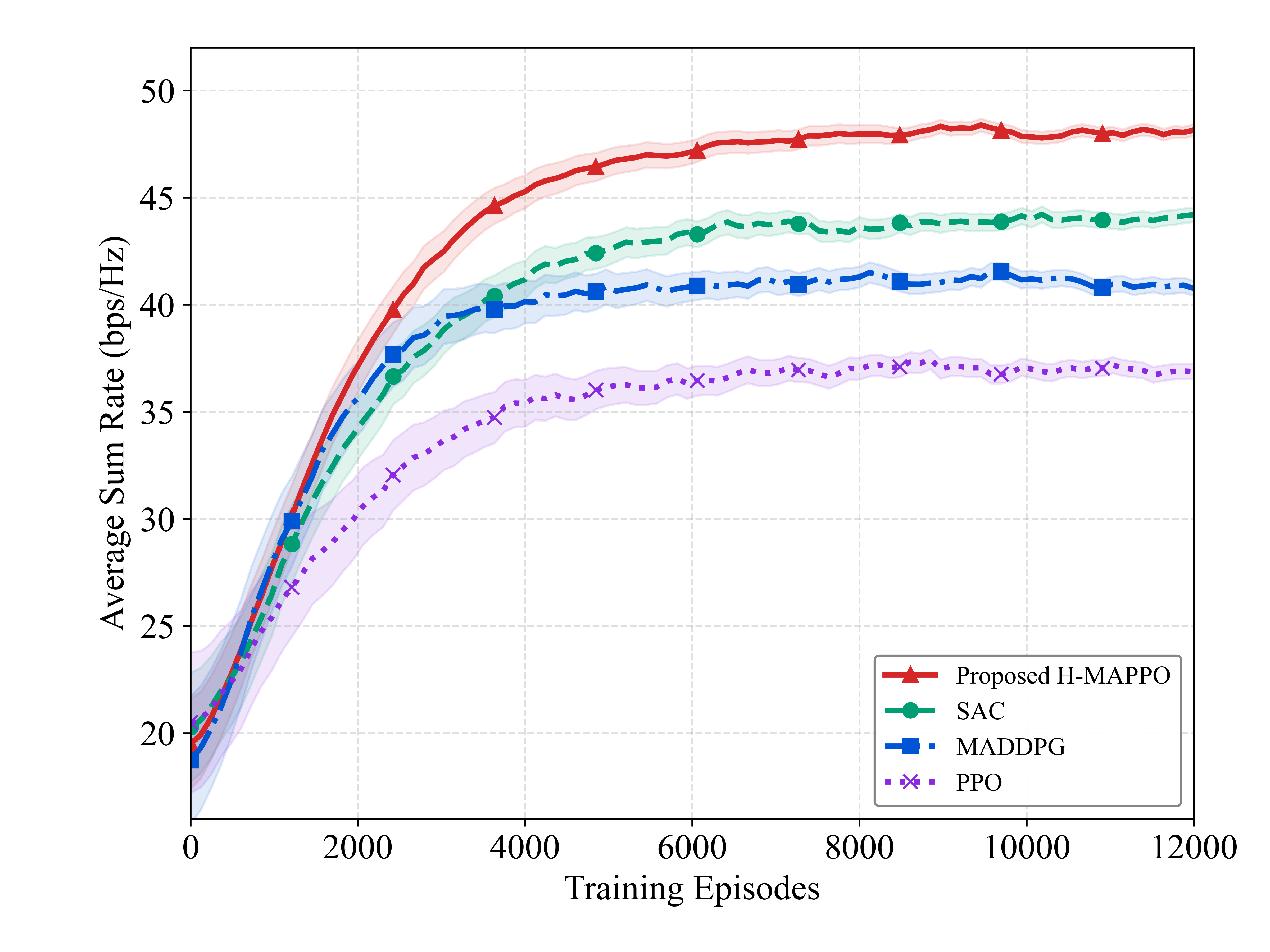}
 \captionsetup{justification=justified}
 \caption{Average sum rate versus training episodes under different DRL algorithms.}
\end{figure}

Assessing the algorithmic superiority of the proposed framework, Fig. 6 presents a performance comparison against established DRL baselines including soft actor-critic (SAC), MADDPG, and PPO.
To ensure a fair comparison, all DRL baselines use the same global state $s_t=\{\mathbf{H}_{\rm eff}^{(t-1)},\mathbf{R}_{\rm user}^{(t-1)}\}$,
reward function in (14), and model-driven action parameterization. For SAC and PPO, a single agent jointly outputs
$\{\mathbf{p},\boldsymbol{\lambda},\tilde{\mathbf{a}}_{\rm SIM}\}$, where $\tilde{\mathbf{a}}_{\rm SIM}\in\mathbb{R}^{2LM}$ is mapped to the SIM phases through the same Cartesian projection as H-MAPPO, while $\{\mathbf{p},\boldsymbol{\lambda}\}$ reconstruct the digital precoder via (9)-(10). MADDPG employs the same $L+1$ agent decomposition and action mapping as H-MAPPO, but adopts off-policy deterministic updates. Under these controlled settings, Fig.~6 shows that H-MAPPO achieves the highest average sum rate with stable convergence, demonstrating the benefits of heterogeneous agent coordination and PPO-based policy optimization.

\begin{figure}[!t]
 \centering
 \captionsetup{labelsep=period} 
 \includegraphics[width=1\columnwidth]{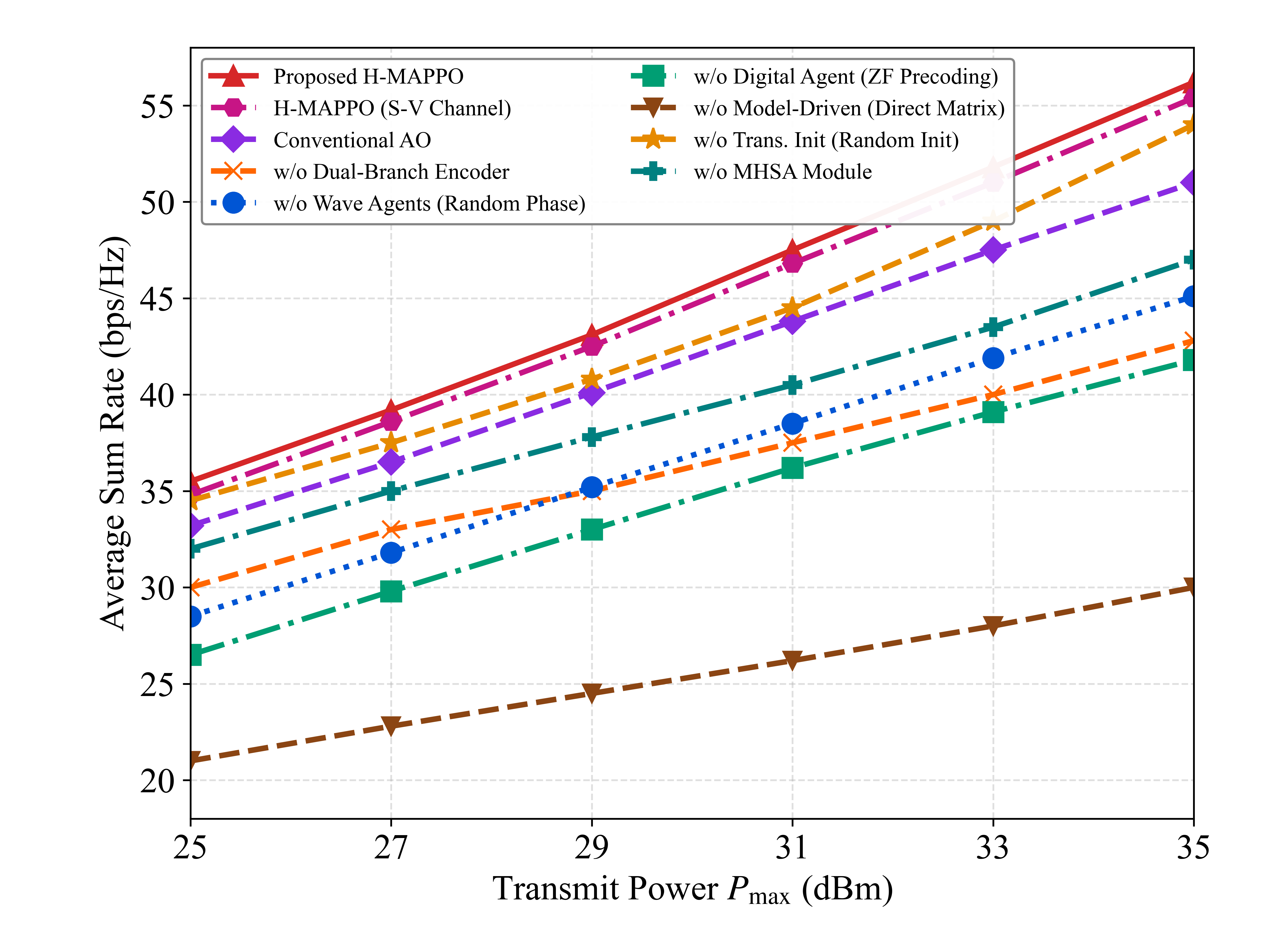}
 \captionsetup{justification=justified}
 \caption{Average sum rate versus the maximum transmit power $P_{\max}$ under different beamforming schemes, component ablations, and a representative S-V channel setting.}
\end{figure}

To quantify the contribution of each component, Fig.~7 presents component-level ablations under identical training settings. Removing either the learned wave-domain component by using random SIM phases or the digital agent by adopting zero-forcing (ZF) precoding substantially degrades the sum rate, confirming their complementary roles in joint wave-digital optimization. Directly learning the full $2NK$-dimensional precoding action causes the largest performance loss, highlighting the importance of the model-driven action-space reduction.  Replacing the dual-branch encoder with a single MLP or removing the MHSA module also consistently reduces performance, demonstrating the benefits of physics-aware feature extraction and global channel dependency modeling.  Moreover, replacing the proposed transparent initialization with random initialization yields lower performance under the same training budget. Furthermore, for the S--V channel [44], we adopt $(N_{\mathrm{cl}},N_{\mathrm{ray}})=(4,5)$, with cluster-center azimuth and elevation angles independently drawn from $\mathcal{U}[-\pi/2,\pi/2]$ and $\mathcal{U}[-\pi/6,\pi/6]$, respectively. The ray angles are generated using independent zero-mean Laplace offsets with scale $5^\circ/\sqrt{2}$. The path gains follow $\mathcal{CN}(0,1)$, with normalization ensuring the same average channel power as the correlated-Rayleigh baseline. H-MAPPO is trained from scratch for each S--V configuration using the same architecture, transparent initialization, and training settings, without transferring Rayleigh-trained weights. The resulting performance remains close to that under correlated Rayleigh fading, demonstrating the effectiveness of H-MAPPO across different small-scale channel models.

\begin{figure}[!t]
    \centering
    \captionsetup{labelsep=period} 
    \includegraphics[width=1\columnwidth]{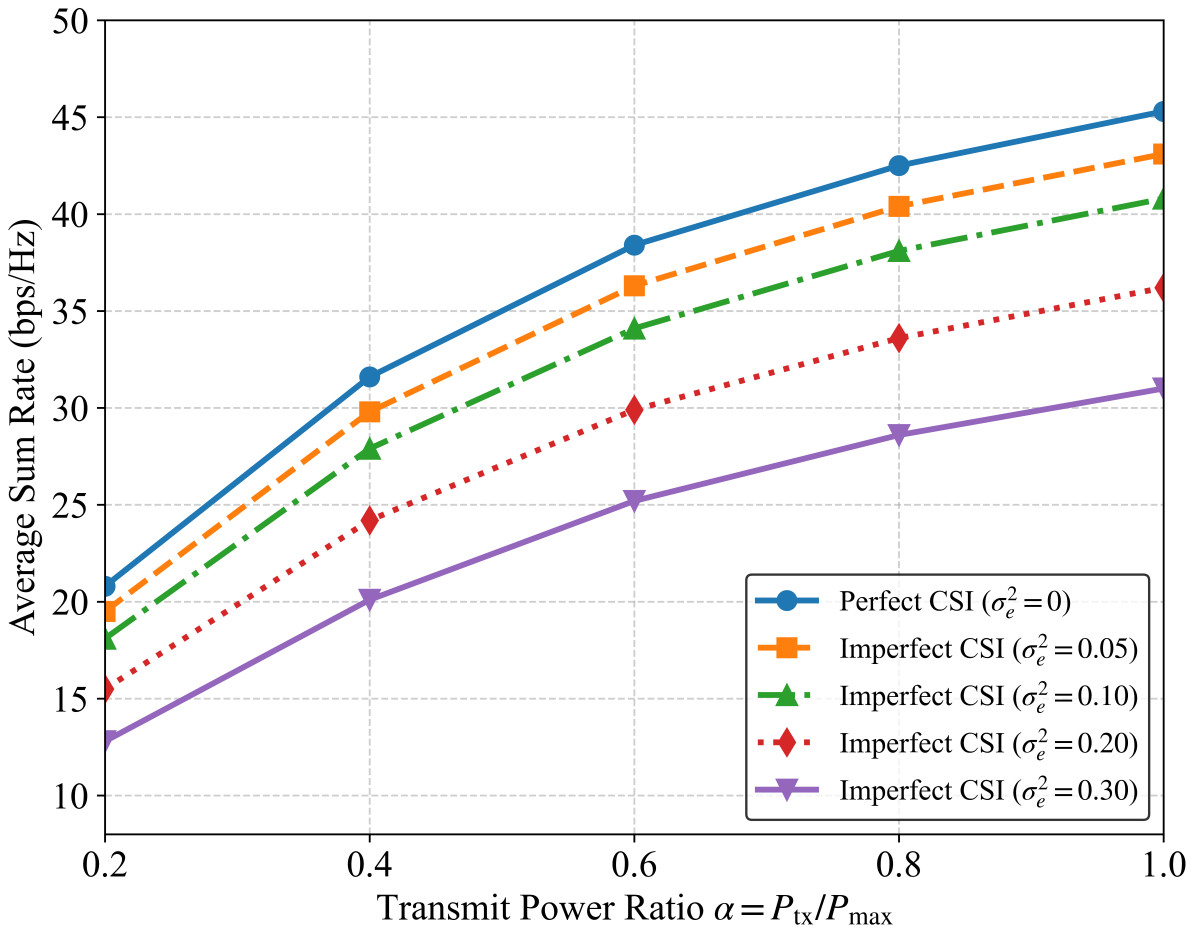}
    \caption{Average sum-rate performance versus transmit power ratio $\alpha = P_{\text{tx}} / P_{\max}$ under imperfect CSI conditions.}
    \label{fig:power_scaling}
\end{figure}

Fig.~8 validates the equality normalization adopted in the digital-domain actor by illustrating the average sum-rate versus the transmit-power scaling ratio
$\alpha=P_{\mathrm{tx}}/P_{\max}$ under both perfect and imperfect CSI conditions. It can be observed that the sum-rate increases monotonically with $\alpha$ across all tested CSI error levels, and consistently attains its maximum at $\alpha=1.0$. This result indicates that, under the considered SIM-assisted architecture, utilizing the full available transmit power yields the best performance, thereby justifying the normalization $\sum_{k=1}^{K} p_k=P_{\max}$ used in the actor design.

\begin{figure}[!t]
 \centering
 \captionsetup{labelsep=period} 
 \includegraphics[width=1\columnwidth]{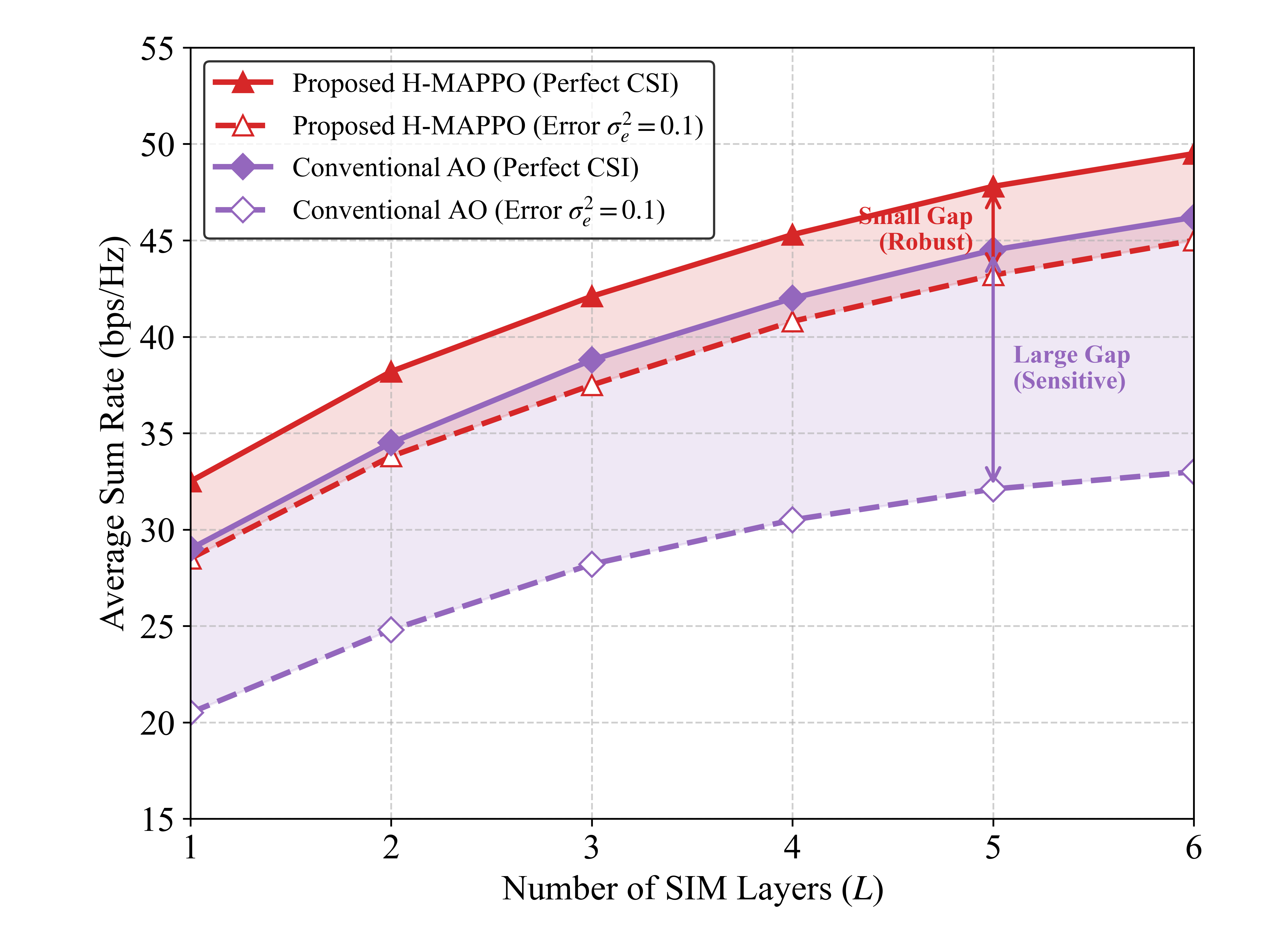}
 \captionsetup{justification=justified}
 \caption{Robustness analysis of the average sum rate against CSI error versus the number of SIM layers $L$.}
\end{figure}

To investigate the robustness against practical channel uncertainties, Fig. 9 introduces an aggregate error variance of $\sigma_e^2=0.1$. 
Crucially, this parameter encapsulates both the channel estimation noise and potential hardware imperfections, e.g., phase drifts or diffractive model mismatches, which cause deviations between the theoretical inference and physical propagation.
Since AO relies on rigid matrix inversions constructed from the estimated channel, even minor element-wise perturbations destroy the orthogonality of the precoder, resulting in severe residual inter-user interference.
In contrast, our H-MAPPO framework demonstrates remarkable resilience with only a marginal sum rate drop.
This advantage stems from the data-driven nature of the heterogeneous agents, which learn to map noisy observations to robust actions based on statistical consistency rather than instantaneous numerical precision.
By capturing the underlying spatial structure through the dual-branch encoder, the learned policy exhibits intrinsic smoothness, effectively generalizing over these aggregate uncertainties and filtering out the noise that cripples mathematical inversions.

\begin{figure}[!t]
 \centering
 \captionsetup{labelsep=period} 
 \includegraphics[width=1\columnwidth]{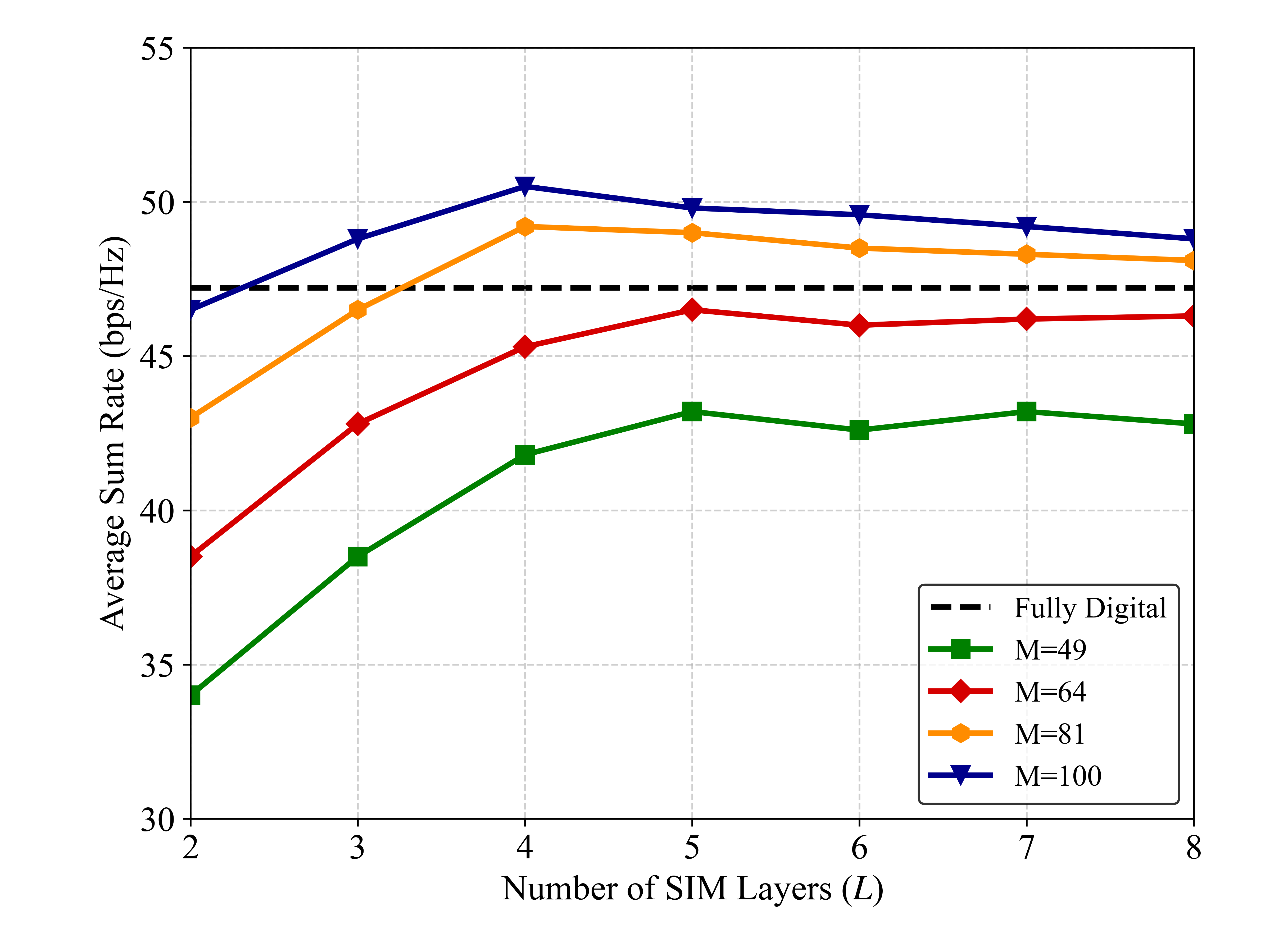}
 \captionsetup{justification=justified}
 \caption{Average sum rate versus the number of SIM layers $L$ for different numbers of meta-atoms $M$.}
\end{figure}

Fig.~10 illustrates the tradeoff between SIM depth and performance. For relatively small $L$, additional layers provide more wave-domain DoFs for channel reshaping and interference suppression. However, each additional layer also introduces another diffraction propagation stage. Under the finite SIM aperture, repeated inter-layer propagation leads to geometric spreading and diffraction spillover, whose cumulative effects may eventually outweigh the diminishing benefits of additional DoFs. Consequently, the sum rate peaks around $L=4$ and slightly decreases with further increases in $L$. This observation highlights the tradeoff between spatial flexibility and propagation loss in the considered phase-only SIM. Notably, increasing the layer count is not the only means of enhancing wave-domain flexibility. The dimensional-adaptation architecture in [45] offers an alternative by adjusting the number of transmitting meta-atoms in intermediate layers at fixed $L$, albeit with absorption-related power loss. While both approaches provide additional design freedom, the non-monotonic behavior reported for the conventional-SIM baseline in [45] concerns error propagation during iterative transfer-matrix synthesis, rather than the end-to-end sum-rate performance examined here. Thus, the preferred layer count may differ across SIM architectures.

\begin{figure}[!t]
 \centering
 \captionsetup{labelsep=period} 
 \includegraphics[width=1\columnwidth]{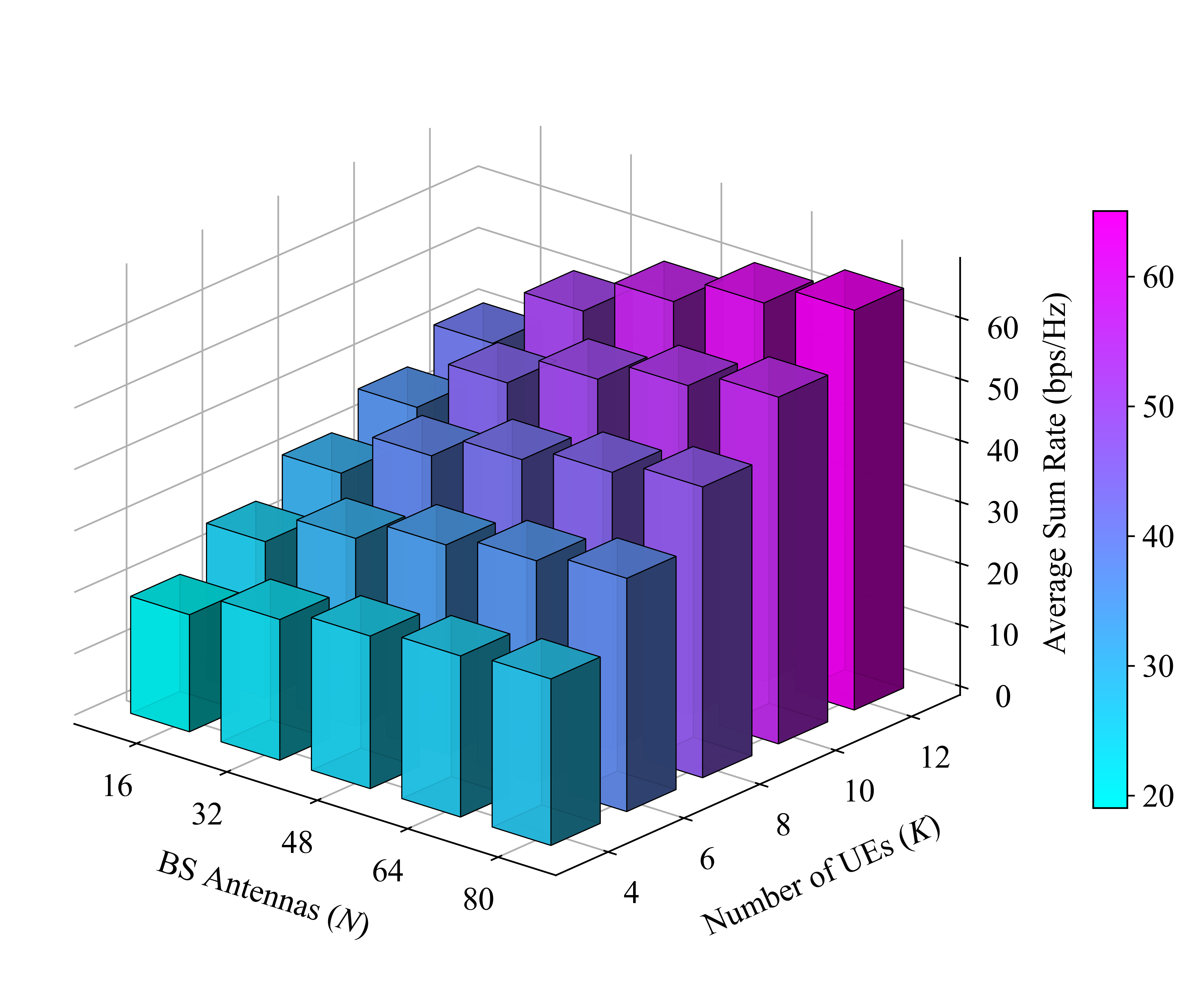}

 \captionsetup{justification=justified}
 \caption{ Average sum rate versus the number of BS antennas $N$ and the number of UEs $K$.}
\end{figure}

In terms of system scalability, Fig.~11 demonstrates the sum-rate performance under varying numbers of BS antennas $N$ and UEs $K$. Increasing $N$ provides higher spatial resolution and array gain, while increasing $K$ enables greater multi-user spatial multiplexing. Moreover, after configuration-specific training, H-MAPPO maintains strong performance in high-load regimes by leveraging the wave-domain agents to decorrelate the effective user channels, thereby alleviating the interference-suppression burden on the digital precoder. It should be noted that the results for different $(N,K)$ configurations are obtained using separately trained models rather than zero-shot inference, since the current network implementation is dimension-specific. Nevertheless, the model-driven reconstruction in (9)-(10) reduces the digital action dimension from $\mathcal{O}(NK)$ to $2K=\mathcal{O}(K)$, which is independent of $N$ and substantially alleviates the growth of the learning space as the antenna array scales.

\section{Conclusion}
This paper addresses the high-dimensional coupling in SIM-assisted communication systems by proposing a physics-aware H-MAPPO framework for joint wave-digital beamforming. This framework decomposes the optimization into heterogeneous agents, where a digital agent exploits the analytical structure of optimal active precoding while wave-domain agents explore the phase manifold, thereby bridging the gap between theoretical rigor and adaptive learning. Simulation results validate that this model-driven strategy not only accelerates convergence by strictly satisfying constraints but also significantly outperforms conventional AO and black-box DRL baselines in terms of performance and robustness against channel uncertainty, providing a feasible and scalable solution for next-generation electromagnetic signal processing.

\end{document}